\documentclass[11pt,a4paper]{article}
\usepackage[T1]{fontenc}
\usepackage[utf8]{inputenc}
\usepackage{lmodern}
\usepackage[margin=26mm]{geometry}
\usepackage{amsmath,amssymb,amsthm,bm}
\usepackage[round,authoryear]{natbib}
\usepackage{microtype}
\usepackage[hidelinks]{hyperref}
\usepackage{booktabs}
\usepackage{graphicx}
\usepackage{xcolor}
\usepackage{placeins}
\graphicspath{{figures/}}
\newcommand{\dd}{\,\mathrm{d}}
\newcommand{\pos}[1]{\left(#1\right)_+}
\newcommand{\icx}{\preceq_{\mathrm{icx}}}
\title{Buckley--Leverett Displacement as a Universal Bound on Saturation Distributions in Heterogeneous Reservoirs}
\author{Sofianos-Panagiotis Fotias\\[0.35em]
\small School of Mining and Metallurgical Engineering\\
\small National Technical University of Athens, Athens, Greece\\
\small \href{mailto:sfotias@metal.ntua.gr}{sfotias@metal.ntua.gr}\\
\small ORCID: \href{https://orcid.org/0009-0005-4810-8314}{0009-0005-4810-8314}}
\date{}
\begin{document}
\maketitle
\vspace{-1.6em}
\begin{abstract}
Immiscible displacement in heterogeneous reservoirs leads to nonuniform saturation distributions as a result of preferential flow and evolving phase mobilities. Although classical Buckley--Leverett theory provides a benchmark for cumulative oil recovery, recovery alone does not describe how displacement is distributed throughout the reservoir. This study investigates whether the ideal Buckley--Leverett solution can also establish fundamental limits on the saturation distributions arising from multidimensional displacement.

We consider incompressible two-phase flow in initially uninvaded reservoirs with a common monotone fractional-flow function, neglecting gravity and capillary forces. Using an entropy inequality associated with the water conservation equation, we derive an upper bound on the water inventory contained within any prescribed fraction of the reservoir pore volume. We demonstrate that the cumulative inventory of the classical Buckley--Leverett profile provides a sharp upper bound for every pore-volume fraction at equal cumulative injection, both before and after breakthrough. This result is independent of the permeability distribution and the evolution of the velocity field.

When cumulative recovery is known, the derived bound further restricts the admissible saturation distributions and establishes a minimum pore volume over which water saturation must have increased. Numerical simulations of heterogeneous reservoirs under dynamically changing well controls illustrate the significance of these restrictions and their dependence on the fractional-flow relationship.

These findings establish a broader interpretation of Buckley--Leverett theory, extending its role from a benchmark for cumulative recovery to a fundamental reference for the concentration of displacement within heterogeneous reservoirs.
\end{abstract}

\section{Introduction}
Waterflooding operations involve the injection of water into a reservoir to displace oil towards production wells. In heterogeneous reservoirs, however, this displacement rarely occurs uniformly throughout the pore space. Spatial variations in permeability and the evolution of phase mobilities lead to preferential flow paths, so that some regions become extensively swept while others retain substantial quantities of oil. Understanding both the extent and the distribution of immiscible displacement is therefore central to reservoir engineering.

The classical Buckley--Leverett theory provides an analytical description of immiscible displacement under idealized one-dimensional flow conditions \citep{buckley1942,welge1952}. Its prediction of cumulative oil recovery provides a reference for assessing displacement efficiency in heterogeneous reservoirs \citep[Chapter~17, p.~253]{blunt2017}. However, cumulative recovery describes the overall extent of displacement without specifying how the invading fluid is distributed throughout the pore space.

To illustrate this distinction, suppose that two reservoirs of equal pore volume have received the same volume of injected water and produced the same volume of oil. For simplicity, let the initial water saturation and residual oil saturation be zero. If 50\% of the reservoir pore volume has been injected and 40\% recovered as oil, the retained water volume in each reservoir is equal to 40\% of its total pore volume. In Scenario A, all of this water could be concentrated in 40\% of the reservoir at unit water saturation. In Scenario B, it could be distributed over 80\% of the reservoir at a water saturation of 0.5. The remaining pore space in each case would contain only oil. Both fields satisfy the same material balance and cannot be distinguished on the basis of total recovery alone. They can, however, be distinguished by ranking the pore space in decreasing order of water saturation and comparing the water inventory within equal volumes: the most saturated 40\% of the pore space contains all of the retained water in Scenario A but only half in Scenario B.

\begin{figure}[htbp]
\centering
\includegraphics[width=\linewidth]{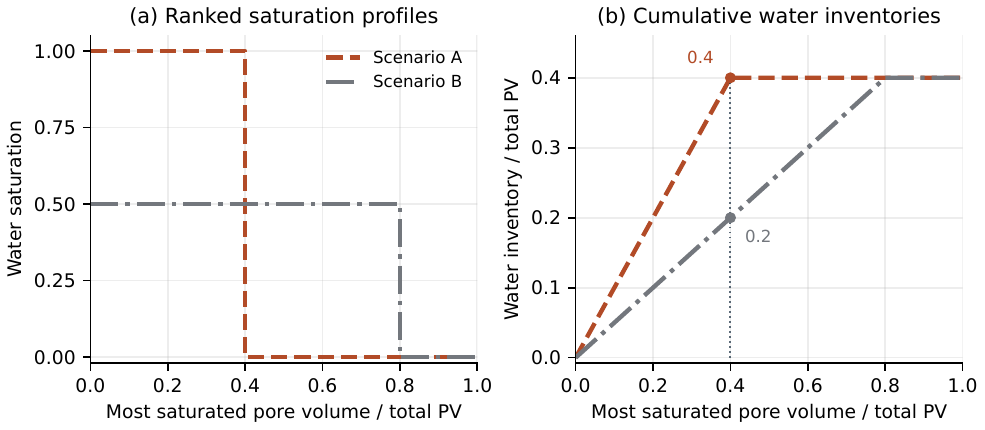}
\caption{Comparison of two hypothetical saturation distributions (Scenarios A and B) with the same retained water inventory. (a) Water saturation ranked in decreasing order over the pore volume. (b) Cumulative water inventory obtained by integrating the corresponding ranked saturation profiles. Both fields retain water equivalent to 40\% of the total reservoir pore volume.}
\label{fig:motivation}
\end{figure}

Figure~\ref{fig:motivation}(a) shows the ranked saturation profiles of the two fields. The area under each profile up to a given pore-volume fraction represents the water inventory within that fraction. Plotting this area as a function of the selected volume gives the cumulative curves in Fig.~\ref{fig:motivation}(b). Both curves end at the same value, but the curve for Scenario A rises more rapidly, reflecting the greater concentration of water within the pore space. Although both fields satisfy material balance, does the physics of immiscible displacement allow both saturation distributions to arise at the same cumulative injection?

The classical Buckley--Leverett solution provides a natural reference for investigating this question. Its saturation profile is already ordered in decreasing saturation along the pore-volume coordinate measured from the injector. Thus, the first fraction of pore volume from the injector is also the most saturated fraction of the same size, and integrating the profile gives the corresponding cumulative inventory. This allows us to investigate whether, at equal cumulative injection and for the same fractional-flow relationship, a heterogeneous displacement can concentrate more water within a given pore volume than the ideal one-dimensional solution. When the selected volume encompasses the entire reservoir, the comparison reduces to that of cumulative oil recovery.

One-dimensional displacement solutions have long been used to describe heterogeneous flow through streamtube and streamline models \citep{thiele1996,hewett1997}. When the reservoir is represented by independent streamtubes sharing a common fractional-flow law, a distributional comparison can be obtained by combining their individual Buckley--Leverett solutions. In a multidimensional reservoir, however, changing well controls and phase mobilities can redistribute flow between different parts of the pore space during displacement. Modern streamline and flow diagnostics account for evolving flow patterns and use quantities such as time of flight to characterize sweep \citep{park2013,lie2019}. The comparison considered here instead concerns the saturation distribution at the observation time, and seeks a bound that does not require the flow paths to be reconstructed or assumed permanent.

In this work, we establish such a bound directly from the water transport equation using the entropy formulation of scalar conservation laws \citep{kruzkov1970}. For entropy-admissible incompressible displacement with a common nondecreasing fractional-flow function, pure water injection into an initially uninvaded reservoir, local fractional-flow production, and no gravity or capillary forces, the analysis yields a restriction independent of the interior velocity history. The classical Buckley--Leverett solution attains this bound simultaneously for all selected pore volumes, both before and after breakthrough. When cumulative oil recovery is also known, the result further constrains how much of the reservoir pore space must contain the retained water. Numerical simulations illustrate these restrictions in heterogeneous reservoirs under changing well controls.

\section{Problem formulation}\label{sec:model}
\subsection{Governing equations}
Consider immiscible displacement of oil by water in a reservoir occupying a finite domain $\Omega\subset\mathbb{R}^d$. The fluids and rock are incompressible, and gravity and capillary forces are neglected. The porosity $\phi(\bm{x})$ and absolute permeability tensor $\bm{K}(\bm{x})$ may vary spatially. The lower and upper water saturation endpoints, $S_{\min}$ and $S_{\max}$, are fixed, with $S_{\max}>S_{\min}$. We introduce the normalized water saturation
\begin{equation}
 s=\frac{S_w-S_{\min}}{S_{\max}-S_{\min}},\qquad 0\leq s\leq 1,
 \label{eq:normalized-saturation}
\end{equation}
where the initial condition is $s(\bm{x},0)=0$. Thus, an initially uninvaded reservoir need not be free of connate water. The effective pore-volume measure and total effective pore volume are defined as
\begin{equation}
 \dd\mu=\omega(\bm{x})\dd\bm{x},\qquad
 \omega=\phi(S_{\max}-S_{\min}),\qquad V=\int_\Omega\dd\mu.
 \label{eq:pv-measure}
\end{equation}
When $S_{\min}=0$ and $S_{\max}=1$, $V$ coincides with the ordinary reservoir pore volume. Otherwise, it represents the pore volume available for displacement of mobile oil between the prescribed endpoints. With these definitions, the product of normalized saturation and effective pore volume gives the increase in water inventory relative to the initial state,
{
\[
 s\,\dd\mu=(S_w-S_{\min})\phi\,\dd\bm{x}.
\]}
All injection and production volumes are expressed at reservoir conditions.

Let $\bm{u}$ be the total Darcy velocity and $f(s)$ the water fractional-flow function. With water and oil mobilities $\lambda_w$ and $\lambda_o$, respectively, the total mobility is $\lambda_t=\lambda_w+\lambda_o$ and the fractional flow is $f=\lambda_w/\lambda_t$. We assume that the same function $f$ applies throughout the reservoir, that it is nondecreasing and Lipschitz continuous on $[0,1]$, and that $f(0)=0$ and $f(1)=1$. The total mobility need not be spatially uniform. For Darcy flow,
\begin{equation}
 \bm{u}=-\lambda_t\bm{K}\nabla p,
 \label{eq:darcy}
\end{equation}
where $p$ is the common phase pressure. For pure water injection and withdrawal according to the local fractional flow, the total-fluid and water balances are
\begin{align}
 \nabla\cdot\bm{u}&=q_i-q_p, \label{eq:total-balance}\\
 \omega\,\partial_t s+\nabla\cdot\bigl(\bm{u}f(s)\bigr)&=q_i-q_pf(s).
 \label{eq:transport}
\end{align}
Here $q_i$ and $q_p$ denote the injection and production rates per unit bulk reservoir volume, respectively, and both are nonnegative.

The velocity field may evolve during displacement as phase mobilities and well operating conditions change. Although Darcy's law (Eq.~\eqref{eq:darcy}) governs the reservoir flow considered here, the analysis developed in this work relies directly on the conservation equations (Eqs.~\eqref{eq:total-balance} and \eqref{eq:transport}) and the entropy admissibility of the transport solution. This allows us to investigate restrictions on saturation distributions independently of the evolution of the velocity field.

Fluid exchange may occur through injection and production wells or through open reservoir boundaries. We consider pure water entering the reservoir and fluids leaving according to the local fractional flow. The remaining boundaries are impermeable. These conditions allow us to describe both conventional multidimensional reservoir displacement and the classical one-dimensional Buckley--Leverett problem within the same transport framework.

\subsection{Material balance}\label{sec:material-balance}
Integrating the water balance (Eq.~\eqref{eq:transport}) over the reservoir and the displacement history gives the total retained water inventory. At an observation time $T$, let $I$ denote the cumulative volume of water entering the reservoir and $W$ the cumulative volume of water leaving it. For wells represented by volumetric source and sink terms and with impermeable boundaries, these volumes are
\begin{equation}
 I=\int_0^T\int_\Omega q_i\dd\bm{x}\dd t,\qquad
 W=\int_0^T\int_\Omega q_pf(s)\dd\bm{x}\dd t.
 \label{eq:well-accounting}
\end{equation}
For open boundaries, $I$ also includes the cumulative water influx (for example, from an aquifer), and $W$ includes the cumulative volume of water leaving through these boundaries. The retained water inventory, measured relative to the initial water saturation, is
\begin{equation}
 M=\int_\Omega s(\bm{x},T)\dd\mu=I-W.
 \label{eq:inventory}
\end{equation}
Because the total fluid volume is constant, the cumulative volume of fluid leaving the reservoir equals $I$. Consequently, the cumulative volume of oil leaving the reservoir equals $M$. This equality holds for the complete reservoir. An increase in water inventory within a particular subregion measures the local decrease in oil inventory, not necessarily the volume of oil produced from that region at the wells. In the following, all comparisons are made at equal cumulative injection $I$, rather than equal elapsed time. The corresponding dimensionless injected volume is $I/V$, where $V$ is the total effective pore volume defined in Eq.~\eqref{eq:pv-measure}.

\subsection{Ranked saturation distributions}\label{sec:distribution}
The material balance established in Section~\ref{sec:material-balance} determines the total retained water inventory but provides no information about its saturation distribution. To overcome this limitation, we rank the reservoir pore space in decreasing order of water saturation. Denote the resulting ranked saturation profile by $s^\downarrow(v)$, with $0<v<V$. In a discretized reservoir, this profile is obtained by sorting the grid cells in decreasing order of saturation and assigning each cell an interval equal to its effective pore volume. As illustrated in Fig.~\ref{fig:motivation}, integrating this profile gives the cumulative water inventory
\begin{equation}
 A(v)=\int_0^v s^\downarrow(w)\dd w,
 \qquad 0\leq v\leq V.
 \label{eq:sorted-inventory}
\end{equation}
The physical meaning of $A(v)$ follows from the equivalent characterization
\begin{equation}
 A(v)=\sup_{\substack{R\subseteq\Omega\\ \mu(R)=v}}\int_R s(\bm{x},T)\dd\mu.
 \label{eq:region-supremum}
\end{equation}
Here $R$ is any measurable region, not necessarily connected. The maximum is obtained by selecting the highest-saturation pore volume, including a suitable portion of any saturation plateau at the selection threshold. 

Thus, $A(v)$ represents the largest water inventory contained within a selected effective pore volume $v$. By definition, $A(0)=0$, while $A(V)=M$ corresponds to the total retained water inventory established in Section~\ref{sec:material-balance}.

Since normalized water saturation cannot exceed unity, integration in Eq.~\eqref{eq:sorted-inventory} gives $A(v)\leq v$. Furthermore, the water inventory within any selected volume cannot exceed the total retained inventory, giving $A(v)\leq M$. Combining these restrictions with $M\leq I$, which follows from Eq.~\eqref{eq:inventory}, we obtain
\begin{equation}
 A(v)\leq\min(v,M)\leq\min(v,I).
 \label{eq:mass-bound}
\end{equation}
The upper limit $\min(v,M)$ corresponds to the first type of hypothetical saturation distribution illustrated in Fig.~\ref{fig:motivation}, with unit normalized saturation over an effective pore volume $M$ and zero elsewhere. This represents the greatest concentration of water permitted by material balance. Our objective is to establish whether the governing displacement physics imposes a more restrictive bound.

\subsection{Excess water inventory}
Ranking the pore space by saturation allows us to compare different displacement outcomes. However, the transport equation describes how saturation evolves at each spatial location. To connect the ranked saturation distribution with the governing transport equation, we introduce the excess water inventory
\begin{equation}
 E(a)=\int_\Omega\pos{s(\bm{x},T)-a}\dd\mu,
 \qquad 0\leq a\leq 1,
 \label{eq:hinge}
\end{equation}
where $a$ denotes a freely selected threshold of normalized water saturation and $(y)_+=\max(y,0)$. For a given threshold, we consider only the portion of saturation exceeding $a$ at each location. For instance, choosing $a=0.6$, a region with normalized water saturation of 0.8 contributes an excess saturation of 0.2, whereas a region with normalized saturation of 0.4 makes no contribution. Integrating these contributions throughout the reservoir gives $E(a)$, which represents the total water inventory in excess of the selected saturation threshold.

By varying the threshold, we obtain information about the concentration of water at different saturation levels. At $a=0$, the entire retained water inventory contributes to the integral, giving $E(0)=M$. As the threshold increases, progressively smaller portions of this inventory contribute, until $E(1)=0$. The function $E(a)$ is therefore nonincreasing. It is also convex because each positive-part contribution $\pos{s-a}$ is convex in $a$.

The relevance of this representation becomes apparent when we return to the cumulative inventory $A(v)$ introduced in Section~\ref{sec:distribution}.

For any region $R$ of effective pore volume $v$ and any threshold $a$, the pointwise inequality $s\leq a+(s-a)_+$ gives
\begin{equation}
 \int_R s\dd\mu\leq av+\int_R\pos{s-a}\dd\mu\leq av+E(a).
 \label{eq:threshold-region}
\end{equation}
Choosing $R$ as the most saturated pore volume, Eq.~\eqref{eq:threshold-region} gives $A(v)\leq av+E(a)$ for every threshold $a$. To obtain equality, we choose $a$ as the saturation at the end of the selected portion of the ranked profile. All saturations within $R$ are then at least $a$, so $(s-a)_+=s-a$ within this region. Furthermore, no saturation outside $R$ exceeds $a$, so the entire excess inventory $E(a)$ is contained within $R$. Both inequalities in Eq.~\eqref{eq:threshold-region} therefore become equalities. Since every other threshold gives an upper bound and the selected threshold gives the exact inventory, we obtain
\begin{equation}
 A(v)=\min_{0\leq a\leq 1}\{av+E(a)\}.
 \label{eq:sorted-dual}
\end{equation}
We can also reverse the comparison by fixing the threshold $a$ and varying the selected volume $v$. Rearranging Eq.~\eqref{eq:sorted-dual} gives $A(v)-av\leq E(a)$ for every $v$. The difference $A(v)-av$ increases as we include pore space with saturation above $a$ and decreases as we include pore space with saturation below $a$. It is therefore maximized by selecting precisely the pore volume with saturation greater than $a$. At this volume, the difference equals the total excess inventory $E(a)$, giving
\begin{equation}
 E(a)=\max_{0\leq v\leq V}\{A(v)-av\}.
 \label{eq:hinge-dual}
\end{equation}
These classical dual representations of integrated quantiles and positive-part expectations are described in \citet{gushchin2017}. Their relevance here is that any upper bound on $E(a)$ over all thresholds immediately yields a bound on $A(v)$ over all pore volumes, without requiring the spatial arrangement of saturation to be known. The remaining problem is therefore to determine what restrictions the governing transport equation imposes on $E(a)$, and whether those restrictions can be attained by a physical displacement solution.

\section{Buckley--Leverett bounds}\label{sec:extremality}
\subsection{Entropy inequality}
In Section~2.4, we established that a restriction on the excess water inventory $E(a)$ leads directly to a restriction on the ranked inventory $A(v)$. We now use the water conservation equation to determine how much excess saturation can be generated during displacement.

For a fixed saturation threshold $a\in(0,1)$, we denote the excess saturation introduced in Eq.~\eqref{eq:hinge} by $\eta_a(s)$ and define the corresponding excess fractional flow $\psi_a(s)$ as
\begin{equation}
 \eta_a(s)=\pos{s-a},\qquad \psi_a(s)=\pos{f(s)-f(a)}.
 \label{eq:entropy-pair}
\end{equation}
The first function measures the portion of saturation above $a$, while the second measures the portion of fractional flow above $f(a)$. Because $f$ is nondecreasing, both functions vanish below the threshold. Above it, their derivatives with respect to saturation are $1$ and $f'(s)$, respectively. Thus $\psi_a'(s)=\eta_a'(s)f'(s)$ almost everywhere, which allows the transport equation to be expressed in terms of excess saturation.

To see this, we first expand the divergence in Eq.~\eqref{eq:transport} and use the total-fluid balance (Eq.~\eqref{eq:total-balance}). For smooth saturation fields, this gives
\begin{equation}
 \omega\,\partial_t s+\bm{u}\cdot\nabla f(s)=q_i[1-f(s)].
 \label{eq:advective-transport}
\end{equation}
Multiplying by the derivative of $\eta_a$, which selects the locations where $s>a$, transforms the accumulation term into $\omega\partial_t\eta_a(s)$ and the transport term into $\bm{u}\cdot\nabla\psi_a(s)$. Restoring the conservative form using Eq.~\eqref{eq:total-balance} gives a balance for excess saturation. In this balance, the two injection terms combine as follows, since $\psi_a(s)=\eta'_a(s)[f(s)-f(a)]$ away from the threshold:
{
\[
\begin{aligned}
 q_i\eta'_a(s)[1-f(s)]+q_i\psi_a(s)
 &=q_i\eta'_a(s)[1-f(s)+f(s)-f(a)]\\
 &=q_i\eta'_a(s)[1-f(a)].
\end{aligned}
\]}
The local fractional flow $f(s)$ thus cancels from the injection term. The complete algebra is provided in Appendix~\ref{app:entropy-derivation}.

Saturation fields can also contain discontinuities, such as the displacement front in the classical Buckley--Leverett solution. The function $\eta_a$ is convex because its slope increases from zero to one at the threshold. In the theory of conservation laws, such convex functions are known as entropy functions. For entropy-admissible solutions, dissipation at saturation discontinuities can only decrease the excess inventory \citep{kruzkov1970}. Appendix~\ref{app:entropy-derivation} explains the sign of this contribution by introducing a small diffusion term. The smooth balance consequently becomes an inequality
\begin{equation}
 \omega\,\partial_t\eta_a(s)+\nabla\cdot[\bm{u}\psi_a(s)]
 \leq q_i[1-f(a)]\mathbf{1}_{\{s>a\}}-q_p\psi_a(s).
 \label{eq:entropy-local}
\end{equation}
Here $\mathbf{1}_{\{s>a\}}$ is one when saturation exceeds the threshold and zero otherwise. The right-hand side describes the contributions of injection and production to the excess-saturation balance. Injection contributes at most $1-f(a)$ per unit volume of water entering the reservoir, whereas production can only remove excess inventory. The precise admissibility conditions are given in Appendix~\ref{app:admissibility}.

We can now proceed in the same manner as for the material balance in Section~\ref{sec:material-balance}, by integrating Eq.~\eqref{eq:entropy-local} over the reservoir and the displacement history. The transport fluxes between internal regions cancel, leaving only contributions from the wells and open boundaries. Initially the excess inventory is zero. At an open boundary, pure water entering the reservoir contributes $1-f(a)$ per unit volume, while fluid leaving carries the excess fractional flow associated with its local saturation.

Let $\mathcal{P}(a)$ denote the cumulative removal of excess inventory through wells and open boundaries. Explicitly,
\begin{equation}
 \begin{split}
 \mathcal{P}(a)={}&\int_0^T\!\int_\Omega q_p\psi_a(s)\dd\bm{x}\dd t\\
 &+\int_0^T\!\int_{\partial\Omega}(\bm{u}\cdot\bm{n})_+\psi_a(s_{\rm tr})\dd A\dd t,
 \end{split}
 \label{eq:entropy-production}
\end{equation}
where $\bm{n}$ is the outward unit normal and $s_{\rm tr}$ is the local saturation at the boundary where fluid leaves the reservoir. Since both contributions are nonnegative, $\mathcal{P}(a)\geq0$. The space--time integration detailed in Appendix~\ref{app:entropy-integration} then gives
\begin{equation}
 E(a)+\mathcal{P}(a)\leq I[1-f(a)],
 \label{eq:entropy-global}
\end{equation}
where $I$ is the total volume of water entering the reservoir, as defined in Section~\ref{sec:material-balance}. At $a=0$, equality holds by material balance, since $E(0)=M$ and $\mathcal{P}(0)=W$. At $a=1$, all terms vanish.

Since removal of excess inventory is nonnegative, the remaining excess water inventory satisfies
\begin{equation}
 \boxed{E(a)\leq I[1-f(a)],\qquad 0\leq a\leq1.}
 \label{eq:raw-envelope}
\end{equation}
The important feature of Eq.~\eqref{eq:raw-envelope} is that the velocity field no longer appears. For a given fractional-flow relationship and cumulative injection, the same restriction applies to every admissible displacement history, even when the flow paths evolve. Through the relationship between $E(a)$ and $A(v)$ established in Section~2.4, we can now translate this restriction into an upper bound on the ranked water inventory.

\subsection{Inventory bound}
In Section~2.4, we showed that the ranked inventory $A(v)$ can be expressed in terms of the excess inventory $E(a)$ by minimizing $va+E(a)$ over the saturation threshold (Eq.~\eqref{eq:sorted-dual}). Section~3.1 now provides an upper bound on $E(a)$ for every threshold. Substituting Eq.~\eqref{eq:raw-envelope} into Eq.~\eqref{eq:sorted-dual} gives
\begin{equation}
 A(v)\leq B_I(v),\qquad
 B_I(v):=\min_{0\leq a\leq1}\{va+I[1-f(a)]\}.
 \label{eq:universal-envelope}
\end{equation}
Here $B_I(v)$ is an upper bound on the amount of water that can be contained within the most saturated effective pore volume $v$ after a cumulative injection $I$.

To understand the minimization, recall the interpretation of $va+E(a)$ in Section~2.4. The term $va$ is the inventory that would be contained in the selected volume at uniform saturation $a$. Any inventory above this level is bounded by the total excess inventory throughout the reservoir, which in turn cannot exceed $I[1-f(a)]$. Increasing $a$ increases the first term but decreases the second. Minimizing their sum gives the tightest bound available from this family of inequalities.

At $a=0$, the expression in braces equals $I$, whereas at $a=1$ it equals $v$. Since both are possible choices in the minimization, $B_I(v)\leq\min(v,I)$. The new bound therefore incorporates the material-balance bound when recovery is unknown in Eq.~\eqref{eq:mass-bound} and can improve upon it through intermediate saturation thresholds.

We have obtained a bound that depends only on the selected pore volume, cumulative injection and fractional-flow relationship. The question is whether any displacement can actually reach it. To answer this, we return to the classical Buckley--Leverett solution.

\subsection{Buckley--Leverett extremality}
Recall from Section~1 that the Buckley--Leverett saturation profile is already ordered in decreasing saturation along the pore-volume coordinate from the injector. Its cumulative inventory is therefore directly comparable to $A(v)$. We now show how this profile arises from the minimization in Eq.~\eqref{eq:universal-envelope}.

\begin{figure}[!htbp]
\centering
\includegraphics[width=\linewidth]{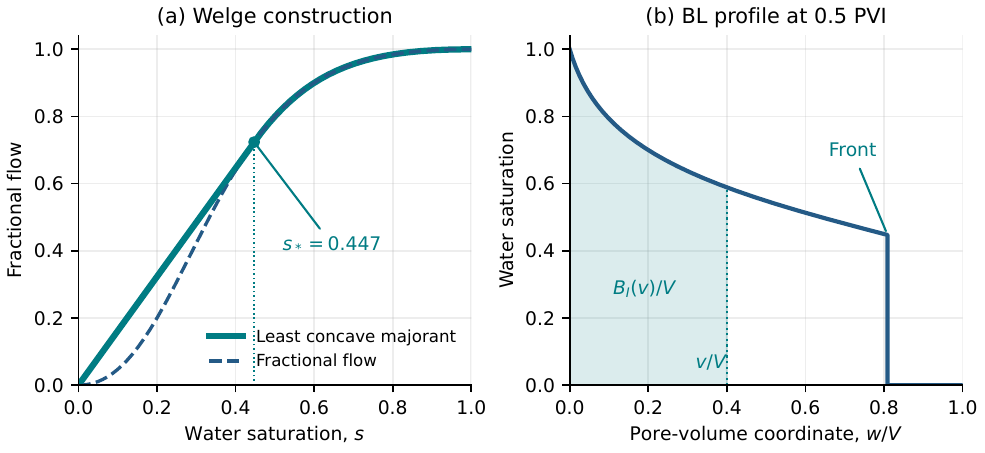}
\caption{Classical Buckley--Leverett construction for quadratic relative permeabilities and viscosity ratio $r=4$. (a) The least concave majorant follows the Welge tangent up to the front saturation $s_*$ and coincides with the fractional-flow curve above it. (b) The resulting saturation profile at $I/V=0.5$. The shaded area up to the illustrative selected volume $v/V=0.4$ gives $B_I(v)/V$.}
\label{fig:welge-construction}
\end{figure}

The classical construction of the displacement front uses the tangent to the fractional-flow curve \citep{buckley1942,welge1952}. More generally, the solution is constructed using the least concave majorant $g$ of $f$, the smallest concave function lying above the fractional-flow curve on $[0,1]$. For a conventional S-shaped fractional-flow curve, this follows the Welge tangent from the origin to the tangent point and retains the fractional-flow curve at higher saturations. For the laws considered here, $g$ is nondecreasing and Lipschitz continuous, with $g(0)=0$ and $g(1)=1$. Figure~\ref{fig:welge-construction}(a) illustrates the construction for quadratic relative permeabilities with an oil-to-water viscosity ratio of 4, as defined in Section~3.4.

The same construction can be used in our bound. For $I>0$, Eq.~\eqref{eq:raw-envelope} implies that $1-E(a)/I$ lies above $f(a)$. Since $E(a)$ is convex, this function is concave and must also lie above the least concave majorant $g(a)$. Rearranging gives the refined threshold restriction
\begin{equation}
 E(a)\leq C_I(a),\qquad C_I(a):=I[1-g(a)].
 \label{eq:concavified-envelope}
\end{equation}
Furthermore, replacing $f$ by $g$ leaves the minimum in Eq.~\eqref{eq:universal-envelope} unchanged, so that
\begin{equation}
 B_I(v)=\min_{0\leq a\leq1}\{va+C_I(a)\}.
 \label{eq:envelope-concave}
\end{equation}
To see why the minimum is unchanged, note that wherever $g$ differs from $f$, it is a straight segment joining two points of contact with $f$. On such a segment the objective in Eq.~\eqref{eq:envelope-concave} is linear in $a$, so its minimum can always be taken at a contact endpoint where $g=f$. The derivations of these two relations are given in Appendix~\ref{app:bl-construction}. This allows us to use the same fractional-flow construction for both the inventory bound and the reference solution.

Consider a one-dimensional tube initially at zero normalized saturation, with pure water entering at one end and fluid leaving at the other. We introduce the effective pore-volume coordinate $w=\int_0^x \mathcal{A}(\xi)\omega(\xi)\dd\xi$, where $\mathcal{A}(x)$ is the cross-sectional area. With no interior wells, the volumetric flow rate $Q(t)$ is constant along the tube. Expressing time in terms of cumulative injection $J(t)=\int_0^t Q(\tau)\dd\tau$ reduces the water conservation equation (Eq.~\eqref{eq:transport}) to
\begin{equation}
 \partial_J s+\partial_w f(s)=0.
 \label{eq:bl-equation}
\end{equation}
Let $b_I(w)$ denote the classical entropy-admissible Buckley--Leverett saturation profile at cumulative injection $I>0$.

\begin{samepage}
On a smooth rarefaction portion of the profile, the characteristic relation of Eq.~\eqref{eq:bl-equation} gives $w=If'(s)$. Independently, if the minimum in Eq.~\eqref{eq:universal-envelope} occurs at a differentiable interior point $a$, its first-order condition is
\[
 \frac{\mathrm{d}}{\mathrm{d}a}\{va+I[1-f(a)]\}=v-If'(a)=0.
\]
\end{samepage}
Thus, on a smooth rarefaction branch, the minimizing threshold is precisely the Buckley--Leverett saturation at the corresponding pore-volume position. The general construction, which also accounts for shocks and endpoints, expresses the classical solution as a maximizer \citep{ketcheson2020}
\begin{equation}
 b_I(w)\in\operatorname*{arg\,max}_{0\leq a\leq1}
 \left\{g(a)-\frac{w}{I}a\right\}.
 \label{eq:bl-profile}
\end{equation}
The maximization in Eq.~\eqref{eq:bl-profile} and the minimization in Eq.~\eqref{eq:envelope-concave} have the same set of optimal thresholds when $w=v$. This follows by writing the latter objective as $I-I[g(a)-(v/I)a]$.

For a fixed threshold, the expression minimized in Eq.~\eqref{eq:envelope-concave} is a straight line in $v$ with slope $a$. At a given $v$, the line corresponding to a minimizing threshold touches $B_I(v)$ from above, because $B_I$ is the minimum over all such lines. Wherever $B_I$ is differentiable, its slope must therefore equal the slope $a$ of that line. By Eq.~\eqref{eq:bl-profile}, this is exactly $b_I(v)$. Since $B_I(0)=0$, integration gives
\begin{equation}
 B_I(v)=\int_0^v b_I(w)\dd w.
 \label{eq:bl-integral}
\end{equation}
Appendix~\ref{app:bl-construction} provides the details of this argument, including the treatment of shocks. Figure~\ref{fig:welge-construction}(b) shows the reference profile and the area that gives its cumulative inventory.

Equation~\eqref{eq:bl-integral} identifies the upper bound derived from the multidimensional conservation equations with the cumulative water inventory of the classical one-dimensional displacement. Because fractional flow is nondecreasing, all waves travel towards the outlet or remain stationary. The profile on a finite tube of effective pore volume $V$ is therefore obtained by retaining the portion $0<w<V$ of the half-line solution, including after breakthrough. Its ranked inventory equals $B_I(v)$ for every $v\in[0,V]$, so the bound is sharp.

\medskip
\noindent\textbf{Theorem 1 (Universal saturation-distribution bound).}
\textit{Under the physical assumptions in Section~\ref{sec:model} and the entropy and boundary conditions in Appendix~\ref{app:admissibility}, every admissible saturation field at cumulative injection $I$ satisfies}
\begin{equation}
 \boxed{\displaystyle
 \int_R s(\bm{x},T)\dd\mu\ \leq\ A(v)\ \leq\ \int_0^v b_I(w)\dd w,
 \qquad \mu(R)=v,\quad 0\leq v\leq V.}
 \label{eq:theorem-one}
\end{equation}
\textit{The bound is attained simultaneously for all $v$ by a finite one-dimensional Buckley--Leverett displacement, before and after breakthrough.}
\medskip

The proof follows from Eqs.~\eqref{eq:region-supremum}, \eqref{eq:universal-envelope} and \eqref{eq:bl-integral}, together with the finite-tube attainment construction. For $I=0$, material balance and nonnegative saturation imply $s=0$, so the statement holds with $b_0=0$.

Sharpness here refers to the class of admissible displacements, which contains the boundary-driven reference tube. It does not mean that the bound can be attained for every prescribed geology, well configuration or set of pressure and rate constraints. The comparison makes no claim about the injection time or hydraulic work required to attain the reference profile.

\subsection{Total recovery}
Theorem~1 establishes a bound on the water inventory within any selected pore volume. If we select the entire reservoir, $v=V$, this inventory is simply $M$, as established in Section~\ref{sec:material-balance}. Using material balance (Eq.~\eqref{eq:inventory}), we obtain
\begin{equation}
 M\leq B_I(V),\qquad W\geq I-B_I(V).
 \label{eq:recovery-ceiling}
\end{equation}
The first inequality recovers the classical Buckley--Leverett recovery benchmark \citep{blunt2017}. The second gives the corresponding minimum cumulative water production. Theorem~1 extends this comparison from the total recovery to the inventory within every fraction of the reservoir pore volume.

To understand what this extension adds, recall the material-balance limit $\min(v,I)$ in Eq.~\eqref{eq:mass-bound}. Before ideal breakthrough, the classical solution retains all the injected water, so the BL recovery bound $B_I(V)=I$ gives no additional information. Within a smaller selected pore volume, however, the saturation profile may contain both oil and water. Its integrated inventory can therefore be smaller than both the selected pore volume and the injected water volume. In this case Theorem~1 provides a stronger restriction even before breakthrough.

The range of volumes for which this occurs depends on the fractional-flow relationship. Let $c_0=g'_+(0)$ and $c_1=g'_-(1)$ be the slopes of the concave majorant introduced in Section~3.3 at its two endpoints. In the classical profile, $Ic_0$ is the position of the leading front and $Ic_1$ is the extent of the unit-saturation region, if present. Between these two positions, the integrated profile lies strictly below the material-balance limit. For $I>0$,
\begin{equation}
 B_I(v)<\min(v,I)\quad\Longleftrightarrow\quad Ic_1<v<Ic_0.
 \label{eq:strict-regime}
\end{equation}
The general derivation is given in Appendix~\ref{app:distributional}. If the fractional-flow curve lies entirely below the diagonal $f(s)=s$, its concave majorant is the diagonal itself. The reference profile then describes piston displacement, and the interval in Eq.~\eqref{eq:strict-regime} is empty. The bound reduces to $\min(v,I)$.

For the numerical examples in Section~\ref{sec:numerical}, we use quadratic relative permeabilities $k_{rw}=s^2$ and $k_{ro}=(1-s)^2$. Substituting these into the fractional-flow definition gives
\begin{equation}
 f(s)=\frac{rs^2}{rs^2+(1-s)^2},\qquad
 r=\frac{\mu_o}{\mu_w},
 \label{eq:corey-flow}
\end{equation}
where $\mu_o$ and $\mu_w$ are the oil and water viscosities. The Welge tangent condition $f'(s_*)=f(s_*)/s_*$ determines the front saturation $s_*$ and the leading slope $c_0$ of the concave majorant. For this law,
\begin{equation}
 s_*=\frac{1}{\sqrt{1+r}},\qquad
 c_0=\frac{1+\sqrt{1+r}}{2},\qquad c_1=0.
 \label{eq:corey-shock}
\end{equation}
Ideal breakthrough occurs when $Ic_0=V$. For example, with $r=4$, this occurs at approximately $0.618$ injected effective pore volumes. Before that point, the total recovery is bounded by the injected volume alone, but Eq.~\eqref{eq:strict-regime} already limits the concentration of water within every positive selected volume smaller than the position of the ideal front. Section~\ref{sec:consequences} explores what these restrictions imply when the actual recovery is known.

\subsection{Excess inventory bounds}
In Section~2.4, we showed that the ranked inventory $A(v)$ and the excess inventory $E(a)$ describe the same saturation distribution. We used the latter to derive Theorem~1. Now that we know the exact bound on $A(v)$, we can use Eq.~\eqref{eq:hinge-dual} to return to the excess-inventory representation. Substituting the Buckley--Leverett bound gives
\begin{equation}
 E(a)\leq \max_{0\leq v\leq V}\{B_I(v)-av\}
 =\int_0^V\pos{b_I(w)-a}\dd w.
 \label{eq:bl-hinge}
\end{equation}
Thus, the excess water inventory of the finite Buckley--Leverett reference also bounds that of the actual reservoir at every saturation threshold. Unlike the injection budget in Eq.~\eqref{eq:raw-envelope} and its refinement $C_I(a)$ in Eq.~\eqref{eq:concavified-envelope}, this bound includes the finite reservoir volume and the water produced by the reference after breakthrough. Appendix~\ref{app:distributional} gives an explicit expression for evaluating it.

This comparison is known as increasing convex order \citep{gushchin2017,shaked2007}. In terms of the saturation distributions, it means that averaging any continuous increasing convex function $h$ of saturation over the pore volume gives a value no larger than that obtained from the Buckley--Leverett reference,
\begin{equation}
 \frac{1}{V}\int_\Omega h(s)\dd\mu
 \leq \frac{1}{V}\int_0^V h(b_I(w))\dd w.
 \label{eq:convex-tests}
\end{equation}
For example, choosing $h(s)=s^2$ weights high saturations more strongly than the mean saturation does. The inequality compares integrated quantities rather than individual saturation values. The proof of this characterization and the comparison with independent streamtubes discussed in Section~1 are given in Appendix~\ref{app:distributional}.

So far, the comparison has been made at equal cumulative injection. The actual and reference reservoirs can therefore retain different amounts of water. We now examine how the bound changes when the retained inventory is also specified.

\section{Bounds at known recovery}\label{sec:consequences}
\subsection{Fixed-inventory bound}
Theorem~1 establishes how much water can accumulate within any selected pore volume at a given cumulative injection $I$. In practice, we may also know how much oil has been recovered. By the material balance in Section~2.2, this determines the retained water inventory $M$. We can use this additional information to further restrict the saturation distribution.

The inventory within a selected portion of the reservoir cannot exceed the total inventory, so $A(v)\leq M$. At the same time, Theorem~1 requires $A(v)\leq B_I(v)$. Both restrictions must be satisfied simultaneously, giving
\begin{equation}
 \boxed{A(v)\leq F_{I,M}(v):=\min\{B_I(v),M\},\qquad 0\leq v\leq V.}
 \label{eq:fixed-envelope}
\end{equation}
Thus, we follow the Buckley--Leverett inventory curve until it reaches the actual retained inventory $M$. Beyond this point, the upper bound remains constant at $M$. Denote by $v_M$ the first pore volume at which this occurs, so that $B_I(v_M)=M$.

What saturation distribution would attain this bound? Recall that the slope of $B_I(v)$ is the classical saturation profile $b_I(v)$. The slope of the new inventory curve therefore gives the profile
\begin{equation}
 b_{I,M}(w)=
 \begin{cases}
 b_I(w), & 0<w<v_M,\\
 0, & v_M<w<V.
 \end{cases}
 \label{eq:fixed-profile}
\end{equation}
The reference now consists of the inlet portion of the classical Buckley--Leverett solution containing exactly $M$ units of water, with the remaining pore space uninvaded.

For positive $M$, this distribution can be realized by injecting the entire volume $I$ into a one-dimensional tube of effective pore volume $v_M$, while the remaining pore volume $V-v_M$ is isolated from flow. The active tube retains $M$ and produces $I-M$ units of water. Its cumulative inventory coincides with Eq.~\eqref{eq:fixed-envelope} at every selected volume. The bound is consequently sharp for positive $M$ over the class of reservoirs allowing isolated pore volume. Appendix~\ref{app:fixed-inventory} gives the construction and its limiting cases.

\textbf{Corollary 1 (Fixed-inventory extremality).} Because the actual and reference fields now have equal total inventories, the distributional comparison in Section~3.5 extends to ordinary convex order. In this case, any continuous convex function $h$ of saturation satisfies
\begin{equation}
 \int_\Omega h(s)\dd\mu\leq\int_0^V h(b_{I,M}(w))\dd w.
 \label{eq:fixed-convex}
\end{equation}
The proof and its connection to established convex-order results are given in Appendix~\ref{app:fixed-inventory}. In Section~4.2, we use this property to derive a further restriction on the amount of intermediate saturation.

\subsection{Physical implications}
We can now return to Scenarios A and B introduced in Section~1. Both contain $0.4V$ units of water. In Scenario A, the water occupies $0.4V$ at unit normalized saturation. In Scenario B, it occupies $0.8V$ at saturation 0.5. Material balance alone cannot distinguish between them.

Suppose that the cumulative injection is $I=0.5V$ and that fractional flow follows the quadratic law in Eq.~\eqref{eq:corey-flow} with $r=4$. From Eq.~\eqref{eq:universal-envelope}, the maximum inventory within a pore volume of $0.4V$ is
\[
 B_I(0.4V)\simeq 0.290V.
\]
Scenario A would require all $0.4V$ units of water to be contained within this volume. Since this exceeds the bound, the distribution cannot arise under the assumed displacement physics. At least $0.110V$ units of water must reside outside any selected region of size $0.4V$, even if we choose the region containing the highest saturations. Scenario B, in contrast, is within the bound.

\begin{figure}[!htbp]
\centering
\includegraphics[width=0.88\linewidth]{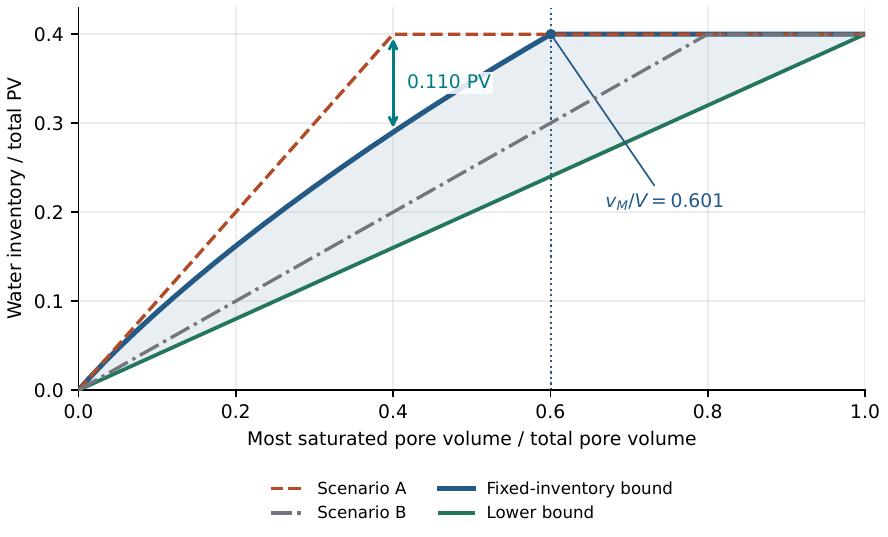}
\caption{Cumulative ranked water inventories of Scenarios A and B for $I/V=0.5$, $M/V=0.4$ and the quadratic fractional-flow law with $r=4$. The shaded region lies between the lower and upper inventory bounds. The upper bound excludes Scenario A. The vertical dotted line marks the minimum occupied pore volume $v_M/V\simeq0.601$. The arrow marks the reduction of $0.110V$ in the upper inventory limit at $v/V=0.4$.}
\label{fig:inventory-example}
\end{figure}

Ranking the pore space also gives a lower bound. The average saturation within the most saturated fraction cannot be less than the reservoir average $M/V$. Combining this observation with Eq.~\eqref{eq:fixed-envelope} gives
\[
 \frac{M}{V}v\leq A(v)\leq F_{I,M}(v),\qquad 0\leq v\leq V.
\]
The lower bound corresponds to uniform saturation throughout the reservoir, while the upper bound describes the maximum concentration of water allowed by the displacement physics. Figure~\ref{fig:inventory-example} shows both bounds and the cumulative inventory curves of Scenarios A and B.

The figure also reveals a restriction on the occupied pore volume. The upper bound first reaches $M$ at $v_M\simeq0.601V$. No smaller pore volume can contain the entire retained inventory. At least 60.1\% of the effective pore volume must therefore have nonzero normalized water saturation, compared with the 40\% required by material balance alone.

\clearpage

The reduction in the upper inventory limit due to displacement physics can be quantified for any selected volume. Comparing the material-balance limit in Eq.~\eqref{eq:mass-bound} with Eq.~\eqref{eq:fixed-envelope}, we define
\begin{equation}
 G_{I,M}(v)=\min(v,M)-\min\{B_I(v),M\}.
 \label{eq:inventory-gain}
\end{equation}
This measures how much the displacement physics reduces the maximum admissible inventory relative to material balance. For the example in Fig.~\ref{fig:inventory-example}, it is the vertical distance between the curve for Scenario A and the theoretical upper bound. The largest reduction occurs at $v=M$ and is given by
\begin{equation}
 \max_{0\leq v\leq V}G_{I,M}(v)=M-B_I(M).
 \label{eq:peak-gain}
\end{equation}
The derivation is provided in Appendix~\ref{app:fixed-inventory}. In our example, the maximum reduction is approximately $0.110V$. More generally, it can be calculated from cumulative injection, recovery and fractional flow without knowing the saturation field. If only the BL recovery bound is known, the same comparison can be made by replacing $M$ with $B_I(V)$. The largest reduction relative to the inventory limit inferred from BL recovery alone is therefore
{
\[
 B_I(V)-B_I\bigl(B_I(V)\bigr).
\]} The numerical values of these reductions are reported in Appendix~\ref{app:evaluation}.

The occupied-volume bound tells us how far the water inventory must be distributed. A further question is whether some of this pore space must be only partially displaced. To quantify intermediate saturation, we use the function $s(1-s)$. It is zero where saturation is either zero or unity and positive wherever displacement is partial. Its integral over the reservoir is therefore zero for Scenario A and equal to $0.2V$ for Scenario B.

At known retained inventory,
{
\[
 \int_\Omega s(1-s)\dd\mu=M-\int_\Omega s^2\dd\mu.
\]}
The convex-order result in Section~4.1 bounds the second integral above by its value for the truncated Buckley--Leverett profile. Since both profiles retain the same inventory $M$, the truncated profile provides a lower bound on the intermediate-saturation integral,
\begin{equation}
 \int_\Omega s(1-s)\dd\mu
 \geq\int_0^{v_M} b_I(w)[1-b_I(w)]\dd w.
 \label{eq:intermediate}
\end{equation}
For the quadratic fractional-flow law and positive retained inventory, the right-hand side is positive. Some intermediate saturation is therefore unavoidable. The derivation and the associated bounds on saturation variance and intermediate-saturation pore volume are given in Appendix~\ref{app:fixed-inventory}.

\subsection{Displacement deficit}
The bounds tell us the largest inventory that a region of given pore volume can contain. When a saturation field is available, we can also measure how far the actual inventory lies below this limit. For a selected region $R$ of pore volume $v$, let $M_R=\int_R s\dd\mu$ denote its water inventory. We call the difference $B_I(v)-M_R$ the displacement deficit.

To interpret this difference, we use a saturation threshold $z$ that minimizes the expression for $B_I(v)$ in Eq.~\eqref{eq:envelope-concave} and satisfies $g(z)=f(z)$, as in Section~3.3. The corresponding excess-inventory budget is $C_I(z)=I[1-f(z)]$. The deficit can then be separated into three nonnegative contributions,
\begin{equation}
 \begin{split}
 B_I(v)-M_R={}&[C_I(z)-E(z)]\\
 &+\int_R\pos{z-s}\dd\mu+\int_{\Omega\setminus R}\pos{s-z}\dd\mu.
 \end{split}
 \label{eq:deficit-decomposition}
\end{equation}

The first term measures the global shortfall in excess inventory relative to the injection budget. The second measures the saturation shortfall below the reference threshold within the selected region. The third measures the excess saturation above that threshold outside the region. Together, they account exactly for the difference between the actual regional inventory and its theoretical upper bound.

For the whole reservoir, material balance gives a particularly simple interpretation,
\[
 B_I(V)-M=W-[I-B_I(V)].
\]
The global displacement deficit is therefore exactly the additional water produced compared with ideal Buckley--Leverett displacement.

Appendix~\ref{app:deficit} derives the identity, describes how the reference threshold is selected and further separates the global excess-inventory shortfall using the entropy budget. The corresponding numerical accounting is reported in Appendix~\ref{app:discrete}.

\section{Numerical investigation}\label{sec:numerical}
In Section~4, we showed that the injected and retained water volumes, together with the fractional-flow function, limit how much water can be concentrated in a given pore volume. We now examine the magnitude of this restriction in simulated heterogeneous reservoirs. We first consider different viscosity ratios, then examine a displacement in which the well rates change during waterflooding and injection continues beyond ideal BL breakthrough.

\subsection{Simulation setup}\label{sec:numdesign}
The simulations consider two-dimensional reservoirs with heterogeneous porosity and scalar isotropic permeability. Initial water and residual oil saturations are zero ($S_{\min}=0$, $S_{\max}=1$), so the normalized saturation $s$ in Eq.~\eqref{eq:normalized-saturation} coincides with the water saturation $S_w$. Quadratic Corey relative-permeability functions are used, with both Corey exponents equal to 2 and unit endpoint permeabilities. Thus $k_{rw}=s^2$ and $k_{ro}=(1-s)^2$, and the fractional flow is given by Eq.~\eqref{eq:corey-flow}, with viscosity ratio $r=\mu_o/\mu_w$. All volumes are expressed in units of the total reservoir pore volume ($V=1$), and cumulative injection is reported in pore volumes injected (PVI), equal to $I/V$.

The outer reservoir boundary is impermeable. Two injectors supply pure water, and two producers withdraw fluids according to the local fractional flow. Total injection and production rates are equal and remain constant.

The governing equations are solved using a custom reservoir simulator developed in Python. The numerical formulation and solution procedure are described in Appendix~\ref{app:numerics}.

\begin{figure}[htbp]
\centering
\includegraphics[width=\linewidth]{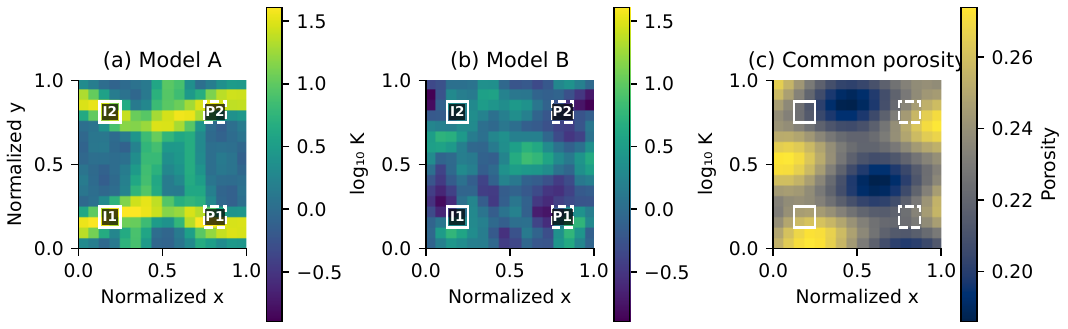}
\par\medskip
\includegraphics[width=0.95\linewidth]{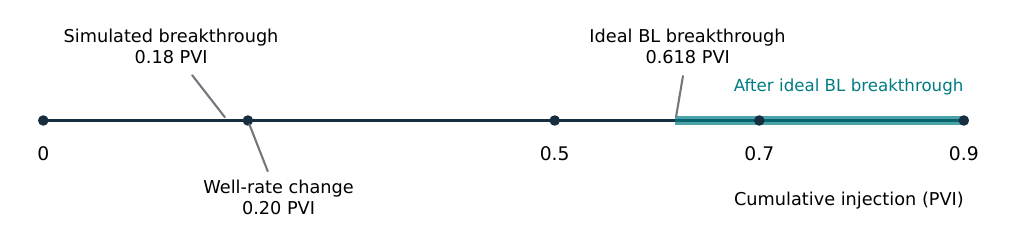}
\caption{Reservoir models and experimental chronology. The permeability fields of Models A and B and their common porosity are shown on the $16\times16$ grid. Permeability is expressed in dimensionless model units. Solid and dashed outlines identify injector and producer regions, respectively. The timeline gives the evaluation points and well-rate change in Experiment 2, together with the simulated and ideal BL breakthrough times.}
\label{fig:geology}
\end{figure}

The two reservoir models occupy a unit square. Model A contains two high-permeability channels with local restrictions and cross-connections, while Model B has distributed permeability heterogeneity. Both have the same spatially varying porosity. As shown in Fig.~\ref{fig:geology}, each well is represented by a group of grid cells arranged in a square. Each square covers one eighth of the reservoir length in both directions. The well rate is distributed uniformly over this area, which remains unchanged as the grid is refined. The underlying permeability and porosity fields are averaged over the cells of each simulation grid (Appendix~\ref{app:rock}).

Table~\ref{tab:experiment-design} summarizes the experimental design. In Experiment 1, the two models, three viscosity ratios and nine well-rate schedules give 54 simulations. Seven schedules maintain constant individual well rates, while two change the rates after 0.20 PVI (Table~\ref{tab:well-rates}). The evaluations at 0.20 and 0.50 PVI yield 108 saturation distributions.

\begin{table}[htbp]
\centering\small
\caption{Overview of the two numerical experiments. Each experiment uses two injectors, two producers and the same quadratic Corey relative-permeability functions.}
\label{tab:experiment-design}
\setlength{\tabcolsep}{4pt}
\renewcommand{\arraystretch}{1.13}
\begin{tabular}{@{}p{0.25\linewidth}p{0.345\linewidth}p{0.345\linewidth}@{}}
\toprule
Parameter & Experiment 1 & Experiment 2\\
\midrule
Objective & Influence of viscosity ratio on the inventory bound and the simulated saturation distribution & Inventory bounds under changing well rates and beyond ideal BL breakthrough\\
Reservoir model & A (channelized), B (distributed heterogeneity) & B (distributed heterogeneity)\\
Viscosity ratio $r$ & 0.25, 1, 4 & 4\\
Corey exponents & 2, 2 & 2, 2\\
Well controls & Nine schedules (Table~\ref{tab:well-rates}) & Schedule 9\\
Grid and timestep & $16\times16$, 0.02 PVI & R01: $16\times16$, 0.02 PVI\newline R02: $32\times32$, 0.02 PVI\newline R03: $64\times64$, 0.02 PVI\newline R04: $64\times64$, 0.01 PVI\\
Final injection (PVI) & 0.50 & 0.90\\
Evaluation points (PVI) & 0.20, 0.50 & 0.20, 0.50, 0.70, 0.90\\
Number of simulations & 54 ($2\times3\times9$) & 4\\
\bottomrule
\end{tabular}
\end{table}

\begin{table}[htbp]
\centering\small
\caption{The nine well-rate schedules used in Experiment 1. Each pair gives the lower and upper well rates as percentages of the respective total injection or production rate. Schedule 9 (bold) is used in Experiment 2. The second stage begins after the evaluation at 0.20 PVI.}
\label{tab:well-rates}
\begin{tabular}{ccccc}
\toprule
 & \multicolumn{2}{c}{Up to 0.20 PVI} & \multicolumn{2}{c}{After 0.20 PVI}\\
\cmidrule(lr){2-3}\cmidrule(lr){4-5}
Schedule & Injection & Production & Injection & Production\\
\midrule
1 & 50/50 & 50/50 & 50/50 & 50/50 \\
2 & 78/22 & 78/22 & 78/22 & 78/22 \\
3 & 22/78 & 22/78 & 22/78 & 22/78 \\
4 & 78/22 & 22/78 & 78/22 & 22/78 \\
5 & 22/78 & 78/22 & 22/78 & 78/22 \\
6 & 78/22 & 50/50 & 78/22 & 50/50 \\
7 & 50/50 & 22/78 & 50/50 & 22/78 \\
8 & 78/22 & 78/22 & 22/78 & 22/78 \\
\textbf{9} & \textbf{50/50} & \textbf{50/50} & \textbf{78/22} & \textbf{22/78} \\
\bottomrule
\end{tabular}
\end{table}

Experiment 2 extends Schedule 9 in Table~\ref{tab:well-rates} for Model B with $r=4$ to 0.90 PVI. The lower injector and upper producer rates increase from 50\% to 78\% of their respective totals after 0.20 PVI. The four simulations use the same underlying reservoir model and well-rate schedule. Runs R01--R03 vary the grid resolution at a fixed timestep, while R03 and R04 isolate the effect of timestep size on the finest grid. Figure~\ref{fig:geology} shows the sequence of events in Experiment 2, including the simulated and ideal BL breakthrough times.

At each evaluation point, the simulator provides the water saturation in every grid cell. We rank the cells by decreasing saturation and calculate the cumulative water inventory $A(v)$ as described in Section~\ref{sec:distribution}. The total retained water is $M=A(V)$. From $I$ and the fractional-flow function, we calculate the BL inventory bound $B_I(v)$ (Eq.~\eqref{eq:universal-envelope}). Knowing $M$ also gives the fixed-inventory bound $F_{I,M}(v)$ (Eq.~\eqref{eq:fixed-envelope}). We plot both bounds together with the simulated cumulative water inventory $A(v)$.

\FloatBarrier
\subsection{Influence of viscosity ratio}\label{sec:constitutive-results}
\begin{figure}[!htbp]
\centering
\includegraphics[width=\linewidth]{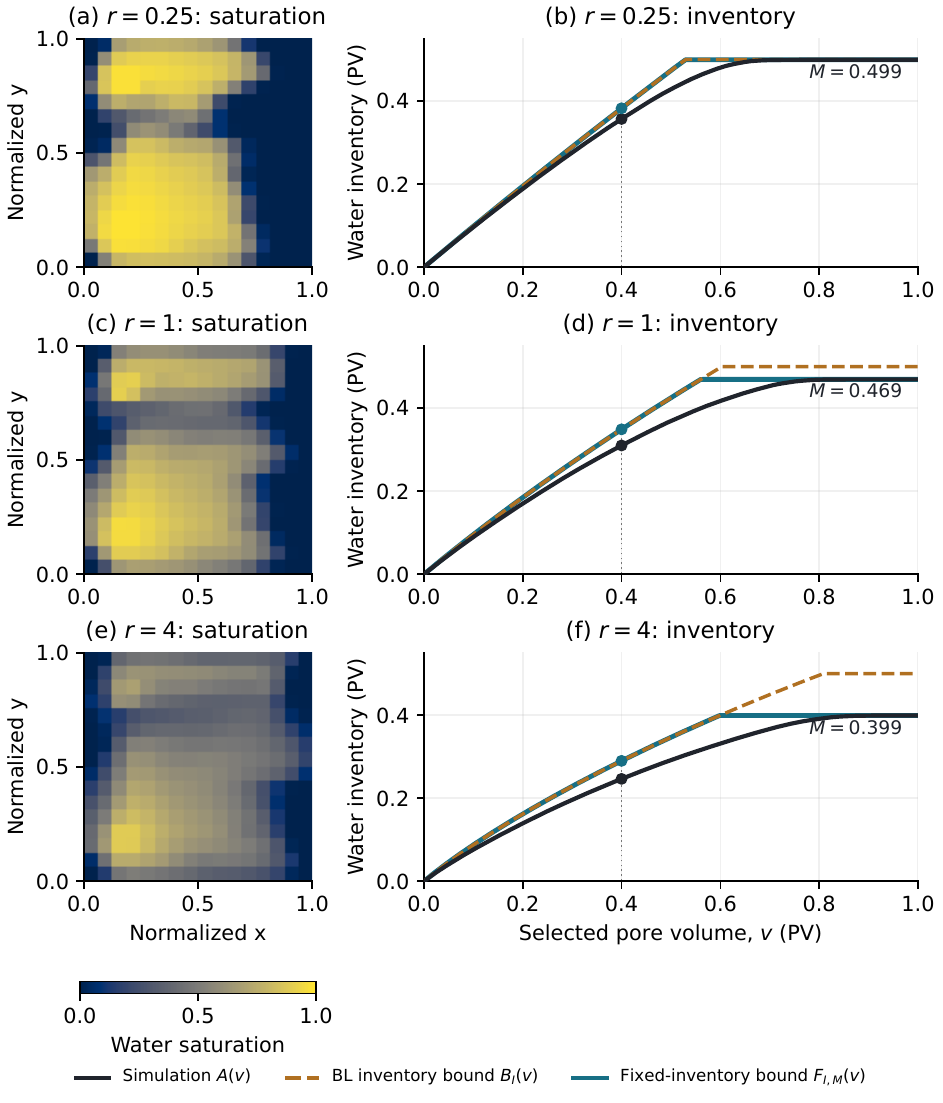}
\caption{Experiment 1: saturation fields (left) and cumulative water inventories (right) for Model B, Schedule 9, at 0.50 PVI. The curves show the simulated inventory $A(v)$, the BL inventory bound $B_I(v)$ and the fixed-inventory bound $F_{I,M}(v)$. The two theoretical bounds coincide until $B_I(v)$ reaches $M$. The markers indicate the inventory in the most saturated 0.40 PV. All three inventory plots use the same axes.}
\label{fig:constitutive}
\end{figure}

The fractional-flow function determines the BL inventory bound through Eq.~\eqref{eq:universal-envelope}. The simulations allow us to examine how close the saturation distributions in heterogeneous reservoirs come to this bound. Figure~\ref{fig:constitutive} compares the saturation fields and cumulative water inventories at 0.50 PVI for the three viscosity ratios, using Model B and Schedule 9 in each case. The reservoir model, well rates and injected volume are identical in these simulations.

Consider the case with $r=4$ (Fig.~\ref{fig:constitutive}e,f). The simulation retains $M=0.399$ PV of water. Its cumulative water inventory $A(v)$ is plotted alongside the two theoretical bounds. Within the most saturated 0.40 PV of the reservoir, the simulation contains 0.246 PV of water, compared with a theoretical maximum of 0.290 PV. At the right-hand end of the plot, both $A(v)$ and $F_{I,M}(v)$ reach the known inventory $M$, while $B_I(V)=0.50$ PV.

For viscosity ratios of 0.25 and 1, the simulated inventories within the same 0.40 PV are 0.357 and 0.310 PV, compared with theoretical maxima of 0.383 and 0.349 PV, respectively. The decrease in the theoretical maximum with increasing viscosity ratio follows directly from the quadratic Corey fractional-flow functions. The simulations show that the actual inventory also decreases in these three cases and lies within approximately 0.03--0.04 PV of the corresponding theoretical maximum at the selected volume.

The three cases in Fig.~\ref{fig:constitutive} are representative examples of the comparison. The cumulative inventory curves of all 108 saturation distributions in Experiment 1 lie within their respective bounds. Figure~\ref{fig:all-inventory-states} in Appendix~\ref{app:evaluation} shows the full set of curves. At both evaluation times, ideal BL breakthrough has not yet occurred for any of the three viscosity ratios. The BL inventory bound therefore provides information on the saturation distribution before the classical BL recovery bound restricts total oil production.

\FloatBarrier
\subsection{Flow redistribution and breakthrough}\label{sec:postbreak-results}
The bound in Section~\ref{sec:extremality} applies even when flow directions change during displacement. Experiment 2 illustrates this property by extending the $r=4$ case in Fig.~\ref{fig:constitutive} to 0.90 PVI. At 0.20 PVI the individual well rates change, while the total injection and production rates remain constant (Table~\ref{tab:well-rates}).

To determine whether the new well rates significantly alter the flow pattern, we calculate the flow field with the original and new rates using the same saturation field at 0.20 PVI. On the finest grid (R04), flow reverses direction across approximately 20\% of the internal cell faces. The change in well rates therefore introduces substantial flow redistribution (Appendix~\ref{app:evaluation}).

\begin{figure}[!htbp]
\centering
\includegraphics[width=\linewidth]{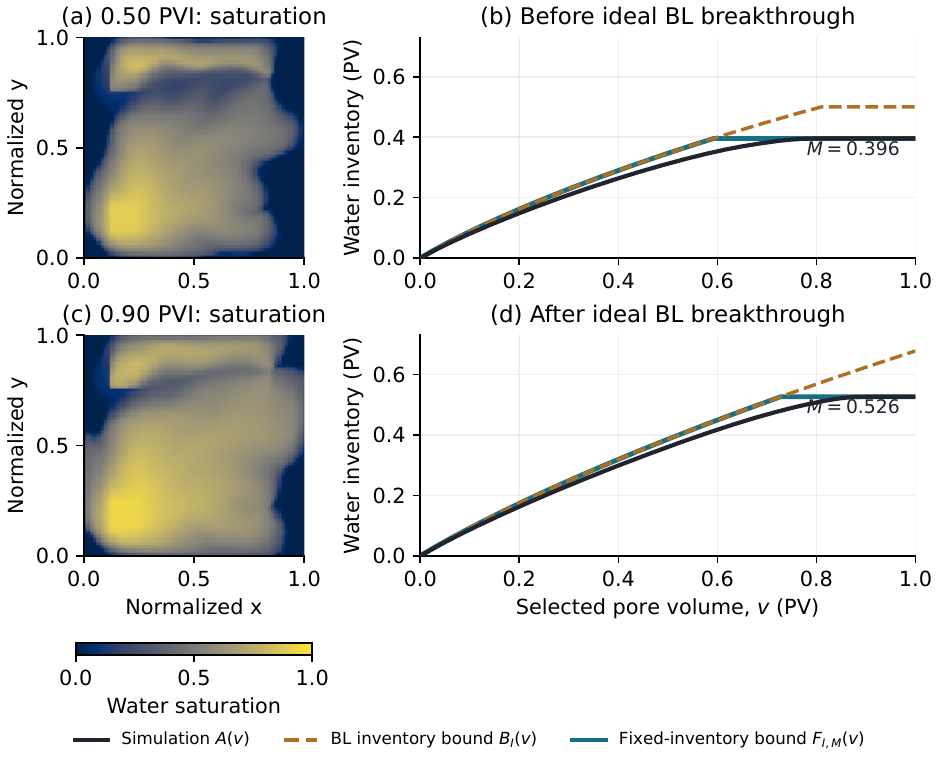}
\caption{Experiment 2, finest grid and smaller timestep (R04). Saturation fields and cumulative water inventories at 0.50 and 0.90 PVI, before and after ideal BL breakthrough, respectively. The same three inventory curves as in Fig.~\ref{fig:constitutive} are shown, using common axes for the two injection volumes.}
\label{fig:fields-envelope}
\end{figure}

The simulated reservoir reaches the water breakthrough criterion at 0.18 PVI, whereas ideal BL breakthrough occurs at 0.618 PVI. Figure~\ref{fig:fields-envelope} compares the cumulative water inventories at 0.50 and 0.90 PVI. Both states follow the change in well rates, but the first precedes ideal BL breakthrough and the second follows it.

At 0.50 PVI, the BL reference retains all of the injected water, while the simulated reservoir retains 0.396 PV. At 0.90 PVI, the BL reference also produces water and its retained inventory is 0.678 PV. The simulated reservoir retains 0.526 PV. Within the most saturated 0.40 PV at this later time, the simulation contains 0.299 PV of water and the theoretical maximum is 0.319 PV.

The simulated cumulative inventory lies below both theoretical bounds at both injection volumes. Thus the same BL construction describes the limit on water concentration after the flow pattern has changed and after ideal breakthrough. The remaining evaluation times and the detailed analytical comparisons are reported in Appendix~\ref{app:evaluation}.

\FloatBarrier
\subsection{Grid and timestep sensitivity}\label{sec:refinement-results}
\begin{figure}[!htbp]
\centering
\includegraphics[width=\linewidth]{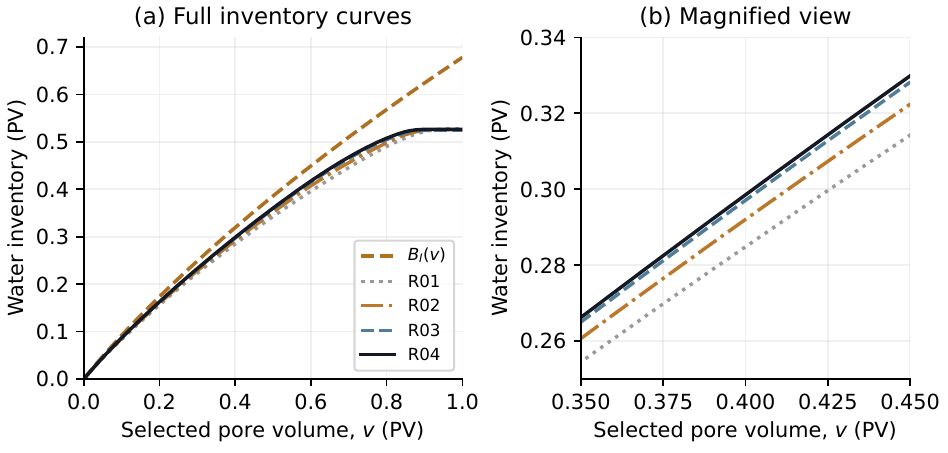}
\caption{Cumulative water inventories at 0.90 PVI for the four grid and timestep combinations in Table~\ref{tab:experiment-design}. (a) Full simulated inventory curves and the common BL inventory bound. (b) Magnified view of the simulated curves over the selected pore-volume interval from 0.35 to 0.45 PV.}
\label{fig:refinement}
\end{figure}

Numerical diffusion can spread water over a larger pore volume, affecting the simulated inventory curves. To examine this effect, we compare the four discretizations of Experiment 2 at equal injected volume. Figure~\ref{fig:refinement} shows their cumulative water inventories at 0.90 PVI.

The simulated curves approach one another as the grid is refined and the timestep is reduced. Within the most saturated 0.40 PV, the cumulative inventory increases from 0.285 PV on the coarsest grid (R01) to 0.299 PV in R04. The theoretical maximum at this volume remains 0.319 PV for all four runs. The numerical discretization therefore affects the observed concentration of water, although a difference from the bound remains at the finest resolution.

At all four evaluation times, the maximum difference between the simulated curves decreases from the first to the second grid refinement. At 0.90 PVI, the difference between the two finer-grid curves is approximately 0.009 PV, while halving the timestep on the finest grid changes the curve by approximately 0.003 PV. These runs show sensitivity to numerical discretization but do not determine the continuum distribution. Detailed comparisons and discrete entropy accounting are given in Appendices~\ref{app:resolution} and \ref{app:discrete}.

\FloatBarrier
\section{Conclusions}\label{sec:conclusions}
This work extends classical Buckley--Leverett theory from a reference for cumulative oil recovery to a fundamental bound on saturation distributions in heterogeneous reservoirs. At equal cumulative water injection, the Buckley--Leverett solution establishes an upper limit on the water inventory contained within any selected pore volume, independently of the permeability distribution and the evolution of the velocity field.

When cumulative oil recovery is known, the derived bound further restricts the saturation distribution. In particular, it establishes a minimum pore volume over which displacement must have occurred and demonstrates that a certain degree of partial displacement is unavoidable. The numerical investigation illustrates these restrictions for different fractional-flow functions, changing well rates and displacement beyond breakthrough.

These findings offer a new perspective on reservoir displacement. Information about the distribution of water within a reservoir can be obtained from cumulative injection, production and fractional flow without reconstructing the underlying flow history. The derived bounds can therefore serve as theoretical references for assessing saturation distributions obtained from reservoir simulation and reservoir characterization. They are particularly valuable during the early stages of displacement, when cumulative recovery alone provides limited information about the distribution of the injected water.

The theoretical development considers incompressible immiscible displacement with a common fractional-flow function, fixed saturation endpoints and an initially uninvaded reservoir. Extending the framework to account for gravity, capillary forces, compressibility and spatially varying fractional-flow functions remains an important direction for future research.

\appendix
\section{Entropy derivation and admissibility}\label{app:admissibility}
\setcounter{equation}{0}
\renewcommand{\theequation}{A.\arabic{equation}}
\subsection{Admissibility conditions}

The comparison class consists of solutions of Eqs.~\eqref{eq:total-balance}--\eqref{eq:transport} with $0<V<\infty$, a time-independent integrable weight $\omega>0$ almost everywhere, $0\leq s\leq1$, integrable nonnegative well densities and an integrable total velocity on $\Omega\times(0,T)$. Assume that saturation has initial and observation-time traces in $L^1(\mu)$ and that the total, phase and entropy fluxes admit integrable normal traces permitting the space--time integration of their distributional balances. The initial trace is zero.

The effective pore-volume measure in Eq.~\eqref{eq:pv-measure} is nonatomic because it has an integrable density with respect to bulk volume. Consequently a suitable part of a saturation plateau can be selected in Eq.~\eqref{eq:region-supremum}. The ranked inventory $A(v)$ is nondecreasing and concave, with derivative $s^\downarrow(v)\in[0,1]$ almost everywhere.

For every $a\in(0,1)$ we require the one-sided distributional entropy inequality \eqref{eq:entropy-local}, with its boundary flux prescribed as follows. Write $u_n$ for the normal total flux (positive outward). The exterior is impermeable except at open boundaries. At each time, the incoming water flux is $u_n$ on $u_n<0$, and the outgoing water flux is $u_n f(s_{\rm tr})$ on $u_n>0$. The corresponding entropy flux is $u_n[1-f(a)]$ on inflow and $u_n(f(s_{\rm tr})-f(a))_+$ on outflow. This sign-based prescription also covers flow reversal. The global integrated inequality \eqref{eq:entropy-global} is understood with these traces. Singular point wells are included only after regularization or with an equivalent admissible flux budget.

This is a conditional transport class, broader than the Darcy subclass in Eq.~\eqref{eq:darcy}. Interior entropy admissibility and the boundary condition are substantive restrictions \citep{kruzkov1970,bardos1979}. Weak conservation alone is insufficient. For example, a unit-saturation piston for the quadratic law with $r=4$ moves at the Rankine--Hugoniot speed of one in the volume-injection coordinates, but is entropy-inadmissible because the flux exceeds the chord between zero and one. We do not derive entropy admissibility, existence or uniqueness for the unregularized coupled Darcy system. For example, existence results for a Helmholtz-regularized two-phase model \citep{coclite2012} concern a different coupled problem. The reference tube used to establish sharpness belongs to the Darcy subclass when its permeability and total mobility permit positive throughflow (for instance, when both are bounded above and away from zero).

\subsection{Derivation of the entropy balance}\label{app:entropy-derivation}
For smooth saturation fields, the product rule applied to the water balance (Eq.~\eqref{eq:transport}) gives
\begin{align*}
 \omega\partial_t s+f(s)\nabla\cdot\bm{u}+\bm{u}\cdot\nabla f(s)
 &=q_i-q_pf(s),\\
 \omega\partial_t s+\bm{u}\cdot\nabla f(s)
 &=q_i-q_pf(s)-f(s)(q_i-q_p)\\
 &=q_i[1-f(s)],
\end{align*}
where the second line uses Eq.~\eqref{eq:total-balance}. This recovers Eq.~\eqref{eq:advective-transport}.

For the functions in Eq.~\eqref{eq:entropy-pair}, write $\chi_a=\mathbf{1}_{\{s>a\}}$. Since $f$ is nondecreasing, the following identities hold almost everywhere, with the left derivative chosen at the threshold:
\begin{align*}
 \eta_a'(s)&=\chi_a,\\
 \psi_a(s)&=\chi_a[f(s)-f(a)],\\
 \psi_a'(s)&=\chi_a f'(s).
\end{align*}
Multiplying Eq.~\eqref{eq:advective-transport} by $\chi_a$ and using the chain rule therefore gives
\begin{equation*}
 \omega\partial_t\eta_a(s)+\bm{u}\cdot\nabla\psi_a(s)
 =q_i\chi_a[1-f(s)].
\end{equation*}
Using the product rule once more,
\begin{align*}
 \omega\partial_t\eta_a(s)+\nabla\cdot[\bm{u}\psi_a(s)]
 &=q_i\chi_a[1-f(s)]+\psi_a(s)\nabla\cdot\bm{u}\\
 &=q_i\chi_a[1-f(s)]+(q_i-q_p)\psi_a(s)\\
 &=q_i\chi_a[1-f(s)+f(s)-f(a)]-q_p\psi_a(s).
\end{align*}
The fractional flow at the actual saturation cancels, yielding the smooth entropy balance
\begin{equation}
 \omega\partial_t\eta_a(s)+\nabla\cdot[\bm{u}\psi_a(s)]
 =q_i\chi_a[1-f(a)]-q_p\psi_a(s).
 \label{eq:app-entropy-smooth}
\end{equation}

\paragraph{Entropy dissipation.} The ordinary chain rule used above need not hold across a saturation discontinuity. The sign of the additional entropy term can be motivated by a vanishing-diffusion regularization. Add $\varepsilon\Delta s$ to the right-hand side of Eq.~\eqref{eq:transport}, with $\varepsilon>0$, and first consider a smooth convex approximation $\eta$ to $\eta_a$. Define the corresponding flux function $\psi$ by $\psi'=\eta'f'$ and choose its integration constant so that $\psi=0$ below the threshold for approximations that vanish there. The same product-rule calculation gives
\begin{equation*}
 \begin{split}
 \omega\partial_t\eta(s)+\nabla\cdot[\bm{u}\psi(s)]={}&
 q_i\eta'(s)[1-f(s)]+(q_i-q_p)\psi(s)\\
 &+\varepsilon\eta'(s)\Delta s.
 \end{split}
\end{equation*}
By the chain and product rules,
\begin{align*}
 \Delta\eta(s)&=\eta'(s)\Delta s+\eta''(s)|\nabla s|^2,\\
 \varepsilon\eta'(s)\Delta s
 &=\varepsilon\Delta\eta(s)-\varepsilon\eta''(s)|\nabla s|^2.
\end{align*}
Convexity implies $\eta''\geq0$, so the last term is nonpositive. For bounded saturations, the term $\varepsilon\Delta\eta(s)$ tends to zero in interior distributions as $\varepsilon\to0$. The nonpositive term can persist in the limit at discontinuities. In a vanishing-diffusion limit for which the transport and source terms converge, the smooth entropy balance thus becomes an inequality. This calculation explains the sign of entropy dissipation but does not establish such convergence for the coupled Darcy system.

Taking smooth convex approximations with derivative tending to $\chi_a$ gives the positive-part entropy pair in Eq.~\eqref{eq:entropy-pair}. Equivalently, the threshold can be approached from above to obtain the one-sided convention $\chi_a=0$ at $s=a$. For admissible solutions the resulting distributional inequality is Eq.~\eqref{eq:entropy-local}. In particular, its injection term is bounded above by $q_i[1-f(a)]$ irrespective of the threshold convention. The analysis uses this inequality as the admissibility condition stated in Appendix~\ref{app:admissibility}.

\subsection{Integrated entropy budget}\label{app:entropy-integration}
Integrate Eq.~\eqref{eq:entropy-local} over $\Omega$ and $0<t<T$. The time-independent effective pore-volume weight and the zero initial normalized saturation give
\begin{equation*}
 \int_0^T\!\int_\Omega\omega\partial_t\eta_a(s)\dd\bm{x}\dd t
 =\int_\Omega\eta_a(s(\bm{x},T))\dd\mu=E(a).
\end{equation*}
The divergence theorem replaces the transport term by the integral of the normal entropy flux over the boundary. Using the flux conditions in Appendix~\ref{app:admissibility}, this is
\begin{equation*}
 \int_0^T\!\int_{\partial\Omega}\pos{u_n}\psi_a(s_{\rm tr})\dd A\dd t
 -(1-f(a))\int_0^T\!\int_{\partial\Omega}\pos{-u_n}\dd A\dd t.
\end{equation*}
Rearranging, and collecting the nonnegative removal terms from the wells and open boundaries in $\mathcal{P}(a)$ as defined in Eq.~\eqref{eq:entropy-production}, gives
\begin{equation}
 \begin{split}
 E(a)+\mathcal{P}(a)\leq [1-f(a)]\bigg(&\int_0^T\!\int_\Omega q_i\chi_a\dd\bm{x}\dd t\\
 &+\int_0^T\!\int_{\partial\Omega}\pos{-u_n}\dd A\dd t\bigg).
 \end{split}
 \label{eq:app-budget}
\end{equation}
Because $q_i\geq0$ and $0\leq\chi_a\leq1$, the quantity in parentheses is no greater than the cumulative entering water volume $I$, which includes both well injection and water influx through open boundaries. This proves Eq.~\eqref{eq:entropy-global}. Dropping $\mathcal{P}(a)\geq0$ yields Eq.~\eqref{eq:raw-envelope}. The endpoint $a=0$ follows directly from Eq.~\eqref{eq:inventory}, and $a=1$ gives zero on both sides.

\section{Buckley--Leverett construction}\label{app:bl-construction}
\setcounter{equation}{0}
\renewcommand{\theequation}{B.\arabic{equation}}
\subsection{Concave envelope of fractional flow}
For each fixed saturation $s$, the function $a\mapsto\pos{s-a}$ is convex. Integrating over the effective pore volume preserves convexity, so $E(a)$ is convex. If $I>0$, Eq.~\eqref{eq:raw-envelope} implies
\[
 1-E(a)/I\geq f(a).
\]
The function on the left is concave, and hence is a concave majorant of $f$. By the definition of the least concave majorant $g$, it is also no smaller than $g$. Rearrangement gives Eq.~\eqref{eq:concavified-envelope}. For $I=0$ the relation follows from $E=0$.

Since $g\geq f$, the minimum of $va+I[1-g(a)]$ cannot exceed the minimum of $va+I[1-f(a)]$. On every open interval where $g>f$, the least concave majorant is affine, so the first objective is affine on that interval. Any minimizer inside such an interval can be moved to a contact endpoint without increasing the objective. A minimizer with $g(a)=f(a)$ thus always exists, at which the two objectives coincide. This proves Eq.~\eqref{eq:envelope-concave}.

\subsection{Identification of the attaining profile}
In the reference tube, multiplying Eq.~\eqref{eq:transport} by the cross-sectional area and using the absence of interior wells gives
\[
 \mathcal{A}\omega\partial_t s+Q(t)\partial_x f(s)=0.
\]
Since $\partial_x w=\mathcal{A}\omega$ and $\partial_t J=Q(t)$, this is Eq.~\eqref{eq:bl-equation} during positive throughflow. During intervals of zero flow the saturation is unchanged. Permeability and mobility enter through the pressure drop needed to sustain the throughflow.

For the Riemann data $s=1$ on $w<0$ and $s=0$ on $w>0$, the classical upper-hull construction for scalar conservation laws gives Eq.~\eqref{eq:bl-profile} \citep{ketcheson2020}. Curved contact portions of $g$ yield rarefactions, while affine segments give discontinuities or contacts at the corresponding similarity speed. At a shock speed the maximizer may be nonunique. Either physical trace gives the same integrated inventory. Nonnegative wave speeds follow from monotonicity of $g$, so restricting the solution to a finite tube with an open outlet introduces no incoming wave there.

For completeness, the minimum of affine functions in Eq.~\eqref{eq:envelope-concave} is concave and $1$-Lipschitz in $v$, since the affine slopes lie in $[0,1]$. At a point $v$ where $B_I$ is differentiable, choose any minimizing threshold $a_v$. For any increment $h$ with $v+h\geq0$, using this same threshold at $v+h$ gives
\[
 B_I(v+h)\leq B_I(v)+h a_v.
\]
For $h>0$ the difference quotient is at most $a_v$ and for $h<0$ it is at least $a_v$. Differentiability then gives $B_I'(v)=a_v$. By Eq.~\eqref{eq:bl-profile}, $b_I(v)$ is one of these minimizing thresholds. Thus $B_I'(v)=b_I(v)$ almost everywhere. Lipschitz continuity permits integration of this derivative, giving Eq.~\eqref{eq:bl-integral} from $B_I(0)=0$. This proof includes nonunique threshold selections at shocks without requiring differentiation of the saturation profile itself.

\subsection{Distributional consequences}\label{app:distributional}
For a saturation field, define $L(z)=\mu(\{s>z\})$, the effective pore volume with saturation above $z$. The identity $\pos{s-a}=\int_a^1\mathbf{1}_{s>z}\dd z$ gives $E(a)=\int_a^1 L(z)\dd z$ by exchanging the order of integration. For the half-line Buckley--Leverett profile, the maximization in Eq.~\eqref{eq:bl-profile} implies that the length above a threshold $z$ is $Ig'(z)$ at almost every $z\in(0,1)$. Indeed, at a differentiable threshold of the concave majorant, the derivative of $g(a)-(w/I)a$ at $a=z$ is positive for $w<Ig'(z)$ and negative for $w>Ig'(z)$. The maximizing saturation therefore lies above or below $z$, respectively, apart from the equality case. Restricting the profile to the finite tube clips the length at $V$. Applying the integral identity to Eq.~\eqref{eq:bl-hinge} yields the sharp finite-volume excess-inventory bound
\begin{equation}
 \boxed{\displaystyle E(a)\leq H_{I,V}(a):=\int_a^1\min\{V,Ig'(z)\}\dd z.}
 \label{eq:finite-hinge}
\end{equation}
Applying the same argument to the reference profile restricted to a volume $v$ gives
\begin{equation}
 B_I(v)=\int_0^1\min\{v,Ig'(z)\}\dd z.
 \label{eq:bl-layer-cake}
\end{equation}
Before the reference front reaches the outlet, $H_{I,V}(a)=C_I(a)$ at every threshold. When $Ic_0>V$, the finite-volume restriction is active for a nonzero interval of low thresholds. Equation~\eqref{eq:finite-hinge} therefore accounts for unavoidable reference water production.

To verify Eq.~\eqref{eq:strict-regime}, note that the endpoint slopes satisfy $0\leq c_1\leq1\leq c_0$ because $g$ is nondecreasing and concave with $g(1)-g(0)=1$. By Eq.~\eqref{eq:bl-layer-cake}, $B_I(v)<v$ precisely when $Ig'(z)<v$ on a set of positive measure, which occurs for $v>Ic_1$. Similarly, $B_I(v)<I=\int_0^1 Ig'(z)\dd z$ precisely when $Ig'(z)>v$ on a set of positive measure, which occurs for $v<Ic_0$. Combining these conditions proves the strict-improvement interval. If $f(a)\leq a$ throughout $[0,1]$, concavity and the endpoint values force $g(a)=a$ and the strict interval is empty. For the quadratic law in Eq.~\eqref{eq:corey-flow}, the derivative is $f'(s)=2rs(1-s)/[rs^2+(1-s)^2]^2$. Substituting into the Welge condition yields $s_*=(1+r)^{-1/2}$ and $c_0=f(s_*)/s_*=(1+\sqrt{1+r})/2$, while $c_1=f'(1)=0$. This gives Eq.~\eqref{eq:corey-shock}.

For independent streamtubes sharing the same fractional-flow law and initially at zero normalized saturation, the combined superlevel volume at a threshold $z$ is
\[
 \sum_k\min\{V_k,I_k g'(z)\}\leq \min\left\{\sum_kV_k,\,g'(z)\sum_k I_k\right\}
\]
for almost every $z$, where $V_k$ and $I_k$ are the effective pore volume and cumulative injection of tube $k$. Integrating over thresholds gives the corresponding excess-inventory comparison, and Eq.~\eqref{eq:sorted-dual} converts it into the integrated-inventory comparison. Theorem~1 establishes the latter restriction without requiring a persistent decomposition into independent tubes.

Let $S$ and $S_{\rm BL}$ denote the saturations obtained by sampling a pore-volume element according to the normalized measure $\mu/V$ in the actual and reference reservoirs, respectively. A continuous increasing convex function on $[0,1]$ is uniformly approximated by increasing convex piecewise-linear functions. Each such function is a constant plus a nonnegative linear term and a nonnegative combination of positive-part functions. The linear term is bounded by Eq.~\eqref{eq:recovery-ceiling}, and each positive-part term by Eq.~\eqref{eq:bl-hinge}. Taking the uniform limit gives Eq.~\eqref{eq:convex-tests}. Conversely, testing with $h(s)=\pos{s-a}$ gives Eq.~\eqref{eq:bl-hinge}. This is the standard characterization $S\icx S_{\rm BL}$ of increasing convex order \citep{gushchin2017,shaked2007}. Ordinary convex order requires equal means and does not generally hold at equal injection. This comparison does not imply a pointwise order of saturation or of volumes above individual thresholds, nor does it establish a maximum contacted volume.

\section{Fixed-inventory consequences}\label{app:fixed-inventory}
\subsection{Attainment and convex order}
For any $0<M\leq B_I(V)$, the continuity and monotonicity of $B_I$, together with $B_I(0)=0$, ensure the existence of a smallest volume $v_M$ satisfying $B_I(v_M)=M$. Set $v_M=0$ when $M=0$. Since $B_I$ is the integral of the nonincreasing profile $b_I$, the truncated profile in Eq.~\eqref{eq:fixed-profile} is nonincreasing, has integral $M$, and satisfies
\[
 \int_0^v b_{I,M}(w)\dd w=B_I(\min\{v,v_M\})=\min\{B_I(v),M\}.
\]
Restricting the classical solution to a boundary-driven active tube of volume $v_M$ and adding isolated, initially uninvaded pore space gives this profile, with water production $I-M$. The construction allows a disconnected domain or impermeable internal partition. If $M=0$, the only possible histogram is identically zero. At positive injection this endpoint need not be physically attainable with a positive-volume flow path, but it is approached as the active volume tends to zero. Attainment in a prescribed connected reservoir with fixed well configurations and pressure constraints is generally unresolved.

Applying Eq.~\eqref{eq:hinge-dual} to Eq.~\eqref{eq:fixed-envelope} shows that every excess-inventory functional is bounded by the corresponding functional of $b_{I,M}$. As in Appendix~\ref{app:distributional}, continuous convex functions can be uniformly approximated by piecewise-linear convex functions. The latter consist of an affine part and a nonnegative linear combination of positive-part functions. Since the two fields have equal inventories and total volumes, the integral of the affine part is identical for both, regardless of its slope. Taking the uniform limit gives Eq.~\eqref{eq:fixed-convex}, the ordinary convex-order comparison \citep{shaked2007}. In terms of integrated quantiles, the construction is a specialization of the classical lattice operations for stochastic orders \citep{muller2006}: intersecting the BL inventory bound with the material-balance limit $\min(v,M)$ gives an integrated-inventory curve with the required mean.

\subsection{Maximum reduction and intermediate saturation}
Since $B_I(v)\leq v$, for $v\leq M$ the difference in Eq.~\eqref{eq:inventory-gain} is $v-B_I(v)$. This is nondecreasing because $B_I$ has slope at most unity. For $v\geq M$, the difference becomes $M-\min\{B_I(v),M\}$, which is nonincreasing because $B_I$ is nondecreasing. Hence a maximum occurs at $v=M$ (not necessarily uniquely), yielding Eq.~\eqref{eq:peak-gain}. The same argument applies with $M$ replaced by $B_I(V)$ for the BL recovery bound. These differences are reductions in upper bounds, not predictions of recovery improvements or of the distance of an actual saturation field from the reference.

Taking $h(s)=s^2$ in Eq.~\eqref{eq:fixed-convex} and subtracting the resulting second-moment inequality from the equality of inventories proves Eq.~\eqref{eq:intermediate}. Since both distributions have mean $M/V$, the same second-moment inequality bounds the variance of the actual distribution by that of the reference. Moreover, $s(1-s)\leq 1/4$ and this product vanishes at $s=0$ and $s=1$. It follows that
\[
 \mu(\{0<s<1\})\geq4\int_0^{v_M} b_I(w)[1-b_I(w)]\dd w.
\]
This last volume bound need not be sharp. Intermediate saturation refers to the continuum saturation variable, rather than microscopic mixing or fluid interfacial area.

\subsection{Displacement deficit derivation}\label{app:deficit}
At a minimizing contact threshold $z$ of Eq.~\eqref{eq:envelope-concave}, we have $B_I(v)=vz+C_I(z)$ and $C_I(z)=I[1-f(z)]$. The pointwise identity $s-z=\pos{s-z}-\pos{z-s}$ gives
\[
 M_R=vz+\int_R\pos{s-z}\dd\mu-\int_R\pos{z-s}\dd\mu.
\]
Using $E(z)=\int_R\pos{s-z}\dd\mu+\int_{\Omega\setminus R}\pos{s-z}\dd\mu$ and subtracting the expression for $M_R$ from $B_I(v)$ gives Eq.~\eqref{eq:deficit-decomposition}. All terms are nonnegative by Eq.~\eqref{eq:concavified-envelope} and the definition of the positive part. The identity applies to any selected region, not only the region of highest saturation. Different minimizing thresholds may change the partition of the deficit but not its sum.

The integrated entropy budget in Section~3.1 also gives the nonnegative remainder
\[
 \mathcal D(a)=I[1-f(a)]-E(a)-\mathcal P(a)\geq0,
\]
where $\mathcal P(a)$ is the cumulative produced excess defined there. At a contact, $C_I(z)-E(z)=\mathcal P(z)+\mathcal D(z)$. The remainder includes unused injection budget and entropy dissipation, as detailed in Appendix~\ref{app:entropy-integration}. For the whole reservoir $M_R=M=I-W$, so the total deficit is $W-[I-B_I(V)]$, as stated in Section~4.3. Appendix~\ref{app:discrete} provides the corresponding discrete accounting.

\clearpage
\section{Numerical methodology}\label{app:numerics}
\setcounter{equation}{0}
\renewcommand{\theequation}{D.\arabic{equation}}
\subsection{Reservoir models}\label{app:rock}
Both models are defined on a unit square of unit thickness. Model A is constructed by superposing two sinusoidally varying high-permeability channels, local restrictions in each channel, two cross-connections and a varying background permeability. Model B is generated from a spatial Fourier field with a fixed pseudorandom seed (20261211). In this model, the logarithm of permeability is scaled to have standard deviation 0.86 before cell averaging. The common porosity field is
\[
 \phi(x,y)=0.23+0.027\sin(2\pi x+2.2y)+0.018\cos(4\pi y-2.9x).
\]
All fields are evaluated at the centers of a $384\times384$ underlying grid. The permeability and porosity assigned to each simulation cell are arithmetic averages over the corresponding block of this grid. Cell pore volumes are proportional to porosity times cell area and are normalized to sum to one. The complete field-generation functions are provided in \texttt{team\_e\_e01/model.py} in the reproducibility package.

The lower-left coordinates of the four well regions I1, I2, P1 and P2 are $(1,1)/8$, $(1,6)/8$, $(6,1)/8$ and $(6,6)/8$, respectively. Each region has side length $1/8$. The individual well rates in Table~\ref{tab:well-rates} are divided uniformly among the cells in each region. Unit total injection and production rates make the time coordinate numerically equal to PVI. The mobility scale is set by $\mu_w=1$ and $\mu_o=r$, giving total mobility $s^2+(1-s)^2/r$ and the fractional flow in Eq.~\eqref{eq:corey-flow}. Permeability is expressed in dimensionless model units, with pressure scaled accordingly.

\subsection{Numerical solver}\label{app:solver}
The pressure solver uses two-point flux approximation (TPFA) on the Cartesian grid with scalar permeability. Upstream fractional flow defines phase transport, and backward Euler is solved using a coupled Newton iteration. The accepted algebraic solution is re-equilibrated in pressure and checked against the nonlinear tolerance of $2\times10^{-9}$ (with a permitted factor of 1.08); local rate, global volume and entropy closure gates in the extension code use a tolerance of $10^{-8}$ in normalized units. A Newton restart from the candidate solution is permitted when re-equilibration increases the residual above the nonlinear acceptance gate. The numerical procedure rejects nonfinite or out-of-range accepted saturation; it does not clip the accepted state after the solve. On the square unit-thickness grid, the stored static transmissibility is $T_{jk}=2K_jK_k/(K_j+K_k)$. The oriented face flux is $q_{jk}=T_{jk}[2\lambda_j\lambda_k/(\lambda_j+\lambda_k)](p_j-p_k)$, using separate harmonic averaging of permeability and mobility. These formulas reproduce all stored face fluxes within $1.67\times10^{-15}$ in normalized rate units. The checkpoint data include the static transmissibilities. The original Newton implementation is included in the reproducibility package.

The peak Courant number is defined as the maximum over all cells of the total outward face flow rate plus the well production rate, multiplied by the timestep and divided by cell pore volume. The timesteps are fixed at the values in Table~\ref{tab:experiment-design}, so the rate change and all evaluation points coincide with accepted timesteps. The $16\times16$ simulations in Experiment 1 use 25 steps each. The four runs in Experiment 2 use 45, 45, 45 and 90 steps, respectively.

\subsection{Numerical evaluation}\label{app:evaluation}
For cell volumes $v_j$ and saturations $s_j$, $E(a)=\sum_j v_j(s_j-a)_+$ is evaluated exactly, and the cumulative water inventory $A(v)$ is piecewise linear at the cumulative volumes of cells sorted by decreasing saturation. For the quadratic law the upper concave envelope has tangent saturation $s_*=1/\sqrt{1+r}$ and initial slope $c_0=(1+\sqrt{1+r})/2$. For $0<v<Ic_0$, the contact threshold solves $f'(z)=v/I$ on $[s_*,1]$; above that volume $B_I(v)=I$. The finite-reference excess-inventory bound is $H_{I,V}(a)=\int_a^1\min(V,Ig'(z))\dd z$. Exact extrema of the differences are evaluated at breakpoints of the simulated curves, analytical branch points and stationary points. In the hinge representation the stationary condition on smooth nonlinear branches is $If'(a)=\mu(s>a)$; the sorted representation includes candidates $v=Ig'(s_j)$ and the cutoff $B_I(v)=M$. Differences between simulated curves are evaluated at the union of knots. The supplied \texttt{envelope.py} implements these calculations.

For an additional quantitative comparison at the selected volume $v=M$, we evaluate the inventory outside that volume. The analytical minimum fraction of retained water outside that volume is $(M-B_I(M))/M$; the observed fraction is $(M-A(M))/M$. The first quantity is calculated from $I$, $M$ and the fractional-flow function. The second is calculated directly from the simulated saturation field. The recorded cell pore volumes and saturation arrays are used to calculate $A(M)$ by linear interpolation at the sorted cell-volume breakpoints. The per-state values for all 108 states in Experiment 1 and 16 states in Experiment 2 are provided in the reproducibility package.

\begin{figure}[!htbp]
\centering
\includegraphics[width=\linewidth]{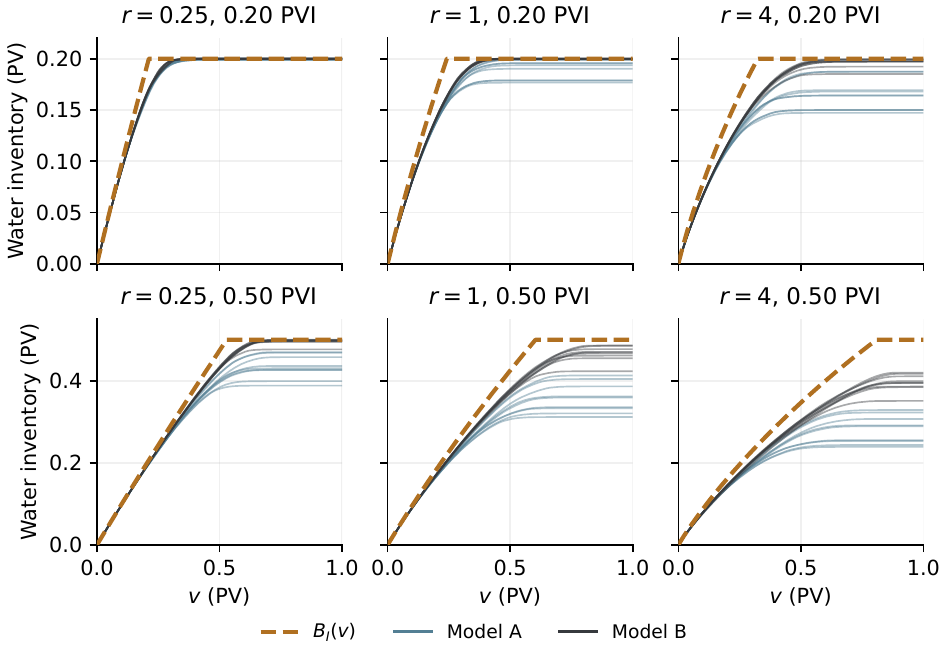}
\caption{Cumulative water inventories for all 108 evaluation states in Experiment 1. Each panel contains 18 simulated inventory curves for the two reservoir models and nine rate schedules, together with the common BL inventory bound for that injection volume and viscosity ratio.}
\label{fig:all-inventory-states}
\end{figure}

Figure~\ref{fig:all-inventory-states} displays the full set of Experiment 1 cumulative inventory curves. At each injection volume and viscosity ratio there are 18 simulated curves, nine for each reservoir model. The same BL inventory bound applies to each of those 18 curves. The fixed-inventory bounds are obtained by restricting this common bound to the retained inventory of each individual state.

Section~4.2 established how to quantify the reduction in the theoretical upper bound relative to BL recovery or material balance. To compare the simulated inventory with the analytical bounds, we also define the maximum vertical distances
\begin{align}
 D_I &= \max_{0\leq v\leq V}\{B_I(v)-A(v)\},\label{eq:num_uncond_gap}\\
 D_{I,M} &= \max_{0\leq v\leq V}\{F_{I,M}(v)-A(v)\}.\label{eq:num_fixed_gap}
\end{align}
The reduction relative to BL recovery depends on $I$, $V$ and the fractional-flow function; the reduction relative to material balance additionally uses the actual recovery $M$. The distances above require the simulated saturation distribution. When comparing two simulations, we use the maximum absolute difference between their cumulative water inventory curves. The quantities are evaluated using the extrema procedure described above.

\begin{figure}[!htbp]
\centering\includegraphics[width=\linewidth]{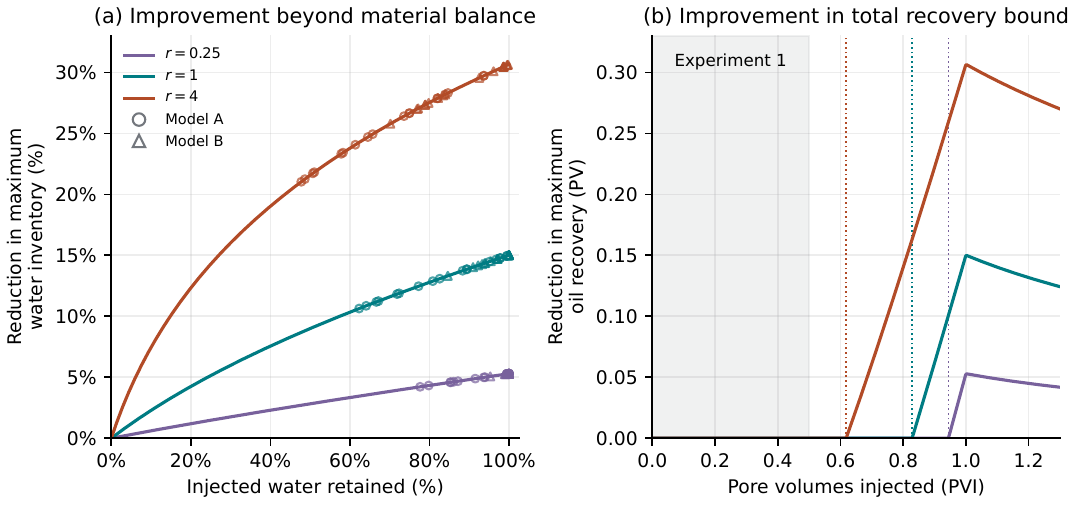}
\caption{Analytical comparisons for the three viscosity ratios. (a) Fraction of retained water that must lie outside the most saturated pore volume of size $M$, as a function of $M/I$. Markers are calculated from the injection and retained inventories of the 108 simulated states. (b) Reduction of the total-recovery upper bound relative to material balance. Vertical lines mark ideal BL breakthrough. Both sets of curves are analytical.}
\label{fig:analytical-comparison}
\end{figure}

From Eq.~\eqref{eq:universal-envelope}, the inventory bound scales with injection as $B_I(v)=I B_1(v/I)$, where $B_1$ is the reference inventory for unit injection. Consequently, the relative reduction depends only on the fraction of injected water retained, $M/I$, and the fractional-flow function:
\begin{equation}
 \frac{M-B_I(M)}{M}=1-\frac{B_1(M/I)}{M/I}.
 \label{eq:normalized_gain}
\end{equation}
Figure~\ref{fig:analytical-comparison} shows this analytical dependence on $M/I$ alongside the reduction of the total recovery bound relative to material balance, $\min(V,I)-B_I(V)$. At 0.50 PVI, the maximum reductions relative to the inventory limit inferred from BL recovery alone are 0.0265, 0.0751 and 0.1533 PV for viscosity ratios of 0.25, 1 and 4, respectively. If the concave majorant is diagonal, the inventory bound gives no improvement over material balance.

Experiment 2 first meets the water breakthrough criterion at 0.18 PVI, using the first accepted step at which cumulative produced water is at least 0.001 PV and combined water cut is at least 1\%. The combined water cut is the sum of water withdrawal rates divided by total withdrawal rate at the accepted implicit state. Ideal breakthrough is 0.618034 PVI. At the change in well rates the pressure is solved twice at the same saturation. For the total-rate-normalized oriented face-flux vectors $q^-$ and $q^+$, the unweighted relative changes are $\|q^+-q^-\|_2/\|q^-\|_2$ and $\|q^+-\alpha q^-\|_2/\|q^+\|_2$, where $\alpha=(q^-\cdot q^+)/\|q^-\|_2^2$. A face is counted as reversing if the signs differ and both magnitudes exceed $10^{-10}\max(\|q^-\|_\infty,\|q^+\|_\infty)$. R04 has 1615 such reversals out of 8064 internal faces. Across the four simulations, the relative change in the face-flux vector is approximately 55\%. The flux arrays are included.

At 0.70 and 0.90 PVI, the minimizing saturation threshold at $v=V$ is $z_V=0.47637$ and 0.52847, respectively. The finite-reference excess-inventory bound is consequently strictly below its unbounded-reference counterpart for $0\leq a<z_V$. At $a=0$, the reductions are 0.06124 and 0.22214 PV, respectively, equal to the produced water of the ideal BL displacement. Before ideal breakthrough the finite and unbounded excess-inventory bounds coincide for this example.

\begin{table}[htbp]
\centering\small
\caption{Inventory bound reductions and simulated recovery for R04. All entries except cumulative injection (PVI) are in reservoir PV. The reductions are $B_I(V)-B_I(B_I(V))$ and $M-B_I(M)$, respectively. The final column is the maximum distance between the simulated inventory and its fixed-inventory bound.}
\label{tab:postbreak}
\setlength{\tabcolsep}{4.5pt}
\begin{tabular}{rrrrrr}
\toprule
PVI & \shortstack{BL recovery\\bound} & \shortstack{Actual\\recovery} & \shortstack{Reduction vs.\\BL recovery} & \shortstack{Reduction vs.\\material balance} & \shortstack{Distance\\below bound}\\
\midrule
0.20 & 0.200 & 0.197 & 0.061 & 0.060 & 0.022\\
0.50 & 0.500 & 0.396 & 0.153 & 0.108 & 0.045\\
0.70 & 0.639 & 0.477 & 0.188 & 0.121 & 0.046\\
0.90 & 0.678 & 0.526 & 0.181 & 0.123 & 0.046\\
\bottomrule
\end{tabular}
\end{table}

\FloatBarrier
\subsection{Numerical verification}\label{app:numverify}
\begin{table}[htbp]
\centering\small
\caption{Numerical diagnostics for Experiment 2. Courant numbers use effective cell volume and total outward face flux plus well production.}
\begin{tabular}{lrrrrr}
\toprule Case & Grid & Step (PVI) & Steps & Newton max. & Courant max.\\
\midrule
R01 & $16\times16$ & 0.02 &45&6&1.55\\
R02 & $32\times32$ & 0.02 &45&9&3.30\\
R03 & $64\times64$ & 0.02 &45&13&6.57\\
R04 & $64\times64$ & 0.01 &90&8&3.28\\
\bottomrule
\end{tabular}
\end{table}
Across all 225 steps the maximum cell phase-rate residual was $1.67\times10^{-10}$, total-rate residual $1.69\times10^{-13}$, global phase-volume residual $5.07\times10^{-13}$ PV and entropy-budget residual $2.35\times10^{-12}$ PV. The recorded accepted saturation extrema across the four runs are zero and 0.93228. The re-equilibrated root residuals are at most $1.06\times10^{-9}$. The original verification replay reproduced the $16\times16$ Experiment 1 saturation, pressure, flux and per-well production through 0.50 PVI. The replay diagnostics and original run manifests are included.

The independent analytical checks using direct minimization and quadrature gave a maximum discrepancy of approximately $1.05\times10^{-15}$ PV. The 1024-cell one-dimensional reference calculations at $r=4$, 0.90 PVI and $r=0.25$, 1.25 PVI gave maximum cumulative inventory errors of $5.80\times10^{-4}$ and $2.53\times10^{-4}$ PV, respectively. For the 108 evaluation states in Experiment 1, the largest positive deviation above any analytical bound is $1.11\times10^{-16}$ PV, within numerical roundoff. Consistency with the analytical bounds is a numerical implementation check. All 16 checkpoints in Experiment 2 were re-evaluated from the supplied saturation and pore-volume arrays. The checkpoint comparisons, flux reconstruction and hash checks can be repeated using the provided scripts. Full reservoir simulation reruns were not executed as part of this editorial revision.

\FloatBarrier
\subsection{Grid and timestep sensitivity}\label{app:resolution}
\begin{figure}[!htbp]
\centering
\includegraphics[width=\linewidth]{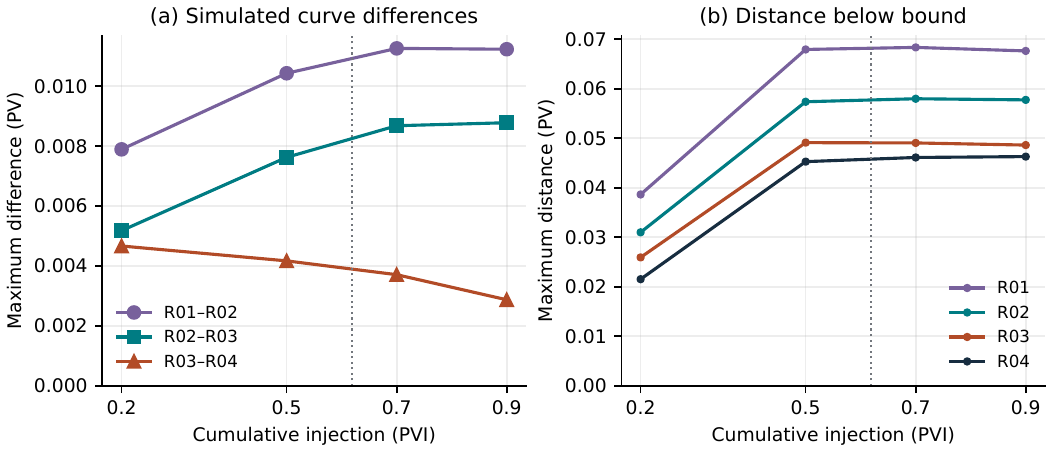}
\caption{Grid and timestep sensitivity for Model B with $r=4$. (a) Maximum absolute difference between simulated cumulative water inventory curves. (b) Maximum distance below the fixed-inventory bound for each simulation, evaluated using its own retained inventory. Case labels correspond to Table~\ref{tab:experiment-design}. Vertical dotted lines mark ideal BL breakthrough.}
\label{fig:full-refinement}
\end{figure}

\begin{table}[htbp]
\centering\small
\caption{Retained inventory $M$ and maximum distance $D_{I,M}$ below the corresponding fixed-inventory bound, both in PV. The conditioning inventory changes across runs.}
\begin{tabular}{llrrrr}
\toprule Quantity & Case & 0.20 PVI &0.50 PVI &0.70 PVI &0.90 PVI\\\midrule
$M$ &R01&0.19709&0.39894&0.47722&0.52756\\
&R02&0.19681&0.39681&0.47607&0.52587\\
&R03&0.19649&0.39460&0.47488&0.52438\\
&R04&0.19715&0.39556&0.47733&0.52626\\\midrule
$D_{I,M}$&R01&0.03864&0.06793&0.06834&0.06763\\
&R02&0.03099&0.05737&0.05797&0.05775\\
&R03&0.02593&0.04911&0.04905&0.04862\\
&R04&0.02152&0.04527&0.04611&0.04629\\\bottomrule
\end{tabular}
\end{table}
\begin{table}[htbp]
\centering\small
\caption{Successive simulated inventory curve differences (PV), computed over all ranked-volume coordinates. The ratio compares the fine-grid timestep correction with the difference between the two finer grids.}
\begin{tabular}{rrrrr}
\toprule PVI & $16\to32$ & $32\to64$ & $64$, half step & Ratio (\%)\\\midrule
0.20&0.00788&0.00517&0.00466&90\\
0.50&0.01042&0.00762&0.00417&55\\
0.70&0.01125&0.00867&0.00370&43\\
0.90&0.01122&0.00877&0.00287&33\\\bottomrule
\end{tabular}
\end{table}
At fixed $I,f$, $F_{I,M}(v)=\min(B_I(v),M)$ is 1-Lipschitz in $M$. Consequently the difference between the two reported distances is bounded by $\|A_1-A_2\|_\infty+|M_1-M_2|$. The table distinguishes changes in inventory from the distributional comparisons. The four runs do not establish an asymptotic continuum gap.

Across the 108 evaluation states in Experiment 1, the maximum reduction relative to the material-balance limit, expressed as a percentage of retained inventory, ranges from 4.2--5.3\%, 10.6--15.0\% and 21.0--30.6\% for viscosity ratios of 0.25, 1 and 4, respectively. The maximum remaining distances below the fixed-inventory bound, as percentages of retained inventory over the 108 evaluation states, are 9.2--17.0\%, 12.2--20.9\% and 13.8--22.5\% for viscosity ratios of 0.25, 1 and 4, respectively. At 0.90 PVI in Experiment 2, the retained inventory decreases by 0.00149 PV from R02 to R03 and increases by 0.00188 PV upon timestep halving. The ratio of the timestep-induced difference to the R02--R03 difference ranges from 33\% to 90\% across the four checkpoints.

\subsection{Discrete entropy and deficit accounting}\label{app:discrete}
For threshold $a$ and an accepted implicit step, subtract $f(a)$ times the total-cell balance from the water-cell balance and test each cell by $\chi_j=\mathbf{1}_{s_j^{n+1}>a}$. For a face carrying total flux of magnitude $|q|$ from cell $j$ to $k$, the internal defect is
\begin{equation}
 \Delta t |q|(\chi_j-\chi_k)[f(s_j^{n+1})-f(a)]\geq 0.
\end{equation}
The sign follows from monotonicity of $f$. The temporal defect is the convex linearization gap $v_j[\eta_a(s_j^n)-\eta_a(s_j^{n+1})+\chi_j(s_j^{n+1}-s_j^n)]\geq0$, where $\eta_a(s)=(s-a)_+$. The produced excess inventory is $\Delta t\sum_j q_{p,j}(f(s_j^{n+1})-f(a))_+$ and the unused injection contribution is $\Delta t\sum_j q_{i,j}[1-f(a)](1-\chi_j)$. Summing these terms over the history, together with the terminal excess inventory, gives $I[1-f(a)]$ for an exact accepted algebraic balance starting from zero. Small closure residuals reflect numerical tolerances. The spatial and temporal terms are discrete defects; the spatial term cannot be equated to physical shock dissipation.

\begin{figure}[htbp]
\centering\includegraphics[width=\linewidth]{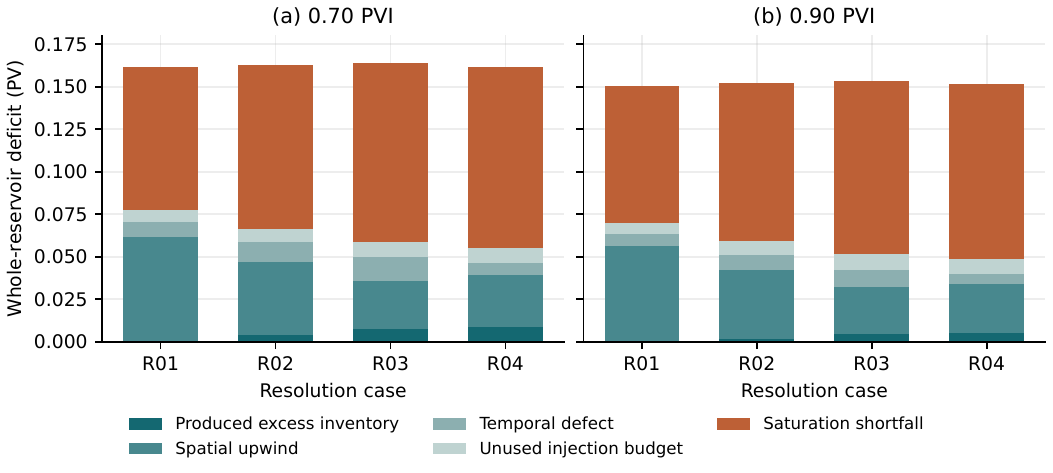}
\caption{Threshold-dependent numerical deficit components at 0.70 and 0.90 PVI. Thresholds are 0.47637 and 0.52847 respectively. These are accounting terms, not causal physical losses.}
\label{fig:discrete}
\end{figure}

For each target and observation time the analytical contact minimizer $z$ is fixed in advance and used as a constant threshold throughout the history to that time. The full-volume deficit is
\begin{equation}
 B_I(V)-M=W-[I-B_I(V)]
 =\mathcal P(z)+\mathcal D(z)+\int_\Omega(z-s)_+\dd\mu.
\end{equation}
Here $\mathcal P$ is the cumulative produced excess inventory and $\mathcal D$ includes the spatial, temporal and unused-source terms. Before ideal breakthrough the reference threshold is zero and this reduces to $W$. At 0.90 PVI the R04 deficit is 0.15161 PV: 0.10268 PV terminal shortfall, 0.00519 PV produced excess inventory, 0.02908 PV spatial defect, 0.00542 PV temporal defect and 0.00922 PV unused injection budget. Figure~\ref{fig:discrete} shows how the partition shifts with resolution even when the total varies little.
The regional analysis uses the full reservoir, the two rectangles $x\in[4/16,12/16]$, $y\in[3/16,7/16]$ or $[9/16,13/16]$, and their union. In R04 at 0.90 PVI the union retains 0.15267 PV and the BL inventory bound exceeds this by 0.04703 PV. Its global entropy gap, within-region shortfall and outside-region excess are respectively 0.01037, 0.02875 and 0.00792 PV (rounded). The most saturated region of that same volume contains 0.18709 PV, illustrating the additional distinction between location and distribution. The 64 extended target--checkpoint identities close within $8.33\times10^{-16}$ PV, and the accumulated global entropy terms close within $2.34\times10^{-12}$ PV. Detailed values are included in the machine-readable deficit tables.

\clearpage
\begingroup\small\setlength{\bibsep}{1.5pt}

\endgroup
\end{document}